# Feel the swirl: how whisker bending signals encode vortices for underwater perception

Biao Geng[1], Sandhya Vaidyanathan[2], Samuel Scheinbach[2], Jessica Shang[2], Qian Xue[1,*] and Xudong Zheng[1,*]

1. Mechanical Engineering Department, Rochester Institute of Technology, Rochester, New York

2. Mechanical Engineering Department, University of Rochester, Rochester, New York

* Corresponding authors. Emails: qxxeme@rit.edu, xxzeme@rit.edu

**Abstract**

Seals can follow hydrodynamic trails left by moving objects, yet how their whiskers encode the vortices within these trails remains unknown. Combining analytical modeling, whisker–flow simulations, and physical sensor measurements, we show that individual vortices produce structured, decodable bending responses. Vortex rotation, core radius, circulation, and passing side generate distinct lift and drag features, enabling a causal algorithm to convert whisker-array bending signals into discrete vortex events. A compact recurrent model then integrates these events to infer the presence, shape, and position of one or two upstream bodies with circular, square, or triangular cross-sections at a single flow speed, achieving over 90% presence accuracy and approximately 10-mm cross-stream localization with physical sensors. These results identify a physical encoding mechanism for whisker-based flow sensing: a compliant whisker converts each passing vortex into a bending waveform from which the vortex properties can be recovered, and the resulting vortex events are sufficient to detect and locate the bodies that shed them.

A blindfolded harbor seal can detect and follow the hydrodynamic trail of an object that moved through the water seconds earlier, tracking the wake over tens of meters without visual or acoustic cues (*1*, *2*). Through water motion interacting with their whiskers, seals can sense properties of the flow (*3*) and extract information about the object that generated it, including its size, shape, and direction of travel (*4*, *5*). This ability represents a remarkable form of perception in which an object is known only through the water it sets in motion.

Hydrodynamic wakes carry information about their sources in the vortices they shed (*6*). Bluff bodies (*7–12*) and swimming animals (*13*, *14*) produce organized vortical wakes whose structure depends on the generating body and can persist long after it has passed. Coherent vortices may therefore transmit information about distant objects that whiskers can detect and decode. Yet the physical basis of this decoding remains unknown. Specifically, it is unclear what a passing vortex writes into a whisker’s bending signal: which vortex properties survive mechanical transduction, how they are represented, and whether they provide sufficient information to reconstruct the object that generated the wake.

Whisker sensitivity and morphology are well characterized. Seal whiskers are densely innervated and responsive to minute water motions (*15–17*). Unlike the smooth, approximately circular whiskers of terrestrial mammals, each seal whisker has a flattened elliptical cross-section whose major and minor axes undulate along the shaft (*18*, *19*). This geometry suppresses self-generated vortex-induced vibration, reducing the background motion against which external disturbances must be detected (*20–23*). Engineered sensors inspired by this morphology can detect wake frequencies, characterize oscillatory flows, and infer background flow direction (*24–31*). Existing approaches, including data-driven perception models, have further shown that sensor signals can be used to infer wake characteristics and object properties (*32–37*). However, they do not resolve how individual vortices are mechanically encoded or how the resulting sensor responses collectively convey object-level information. Resolving this mechanism is essential both for understanding what seals could perceive from a wake and for determining whether artificial decoding models capture transferable physics rather than experiment-specific correlations. Establishing this link requires simultaneous characterization of a vortex and the bending response it produces, measurements difficult to obtain in a behaving animal but accessible in a controlled biomimetic system.

Here, we identify how passing vortices are physically encoded by biomimetic seal whiskers and establish vortex events as an intermediate representation for wake perception. Combining an analytical vortex model, one-way coupled three-dimensional whisker–flow simulations, and physical sensor measurements, we show that individual vortices produce structured, decodable bending responses. Vortex rotation, core radius, circulation, and passing side generate distinct lift and drag features, enabling a causal algorithm to convert whisker-array bending signals into discrete vortex events. We then extract these mechanically encoded vortex events from whisker-array measurements and demonstrate real-time inference of the presence, position, and shape of upstream objects, reaching 0.91 presence accuracy and 10-mm cross-stream localization with physical sensors. These results identify a physical encoding mechanism: a compliant sensor converts a complex wake into discrete, interpretable vortex events that carry enough information to detect and locate unseen objects. The tests cover one or two bodies of three cross-sectional shapes at a single flow speed. Within that scope, the mechanism offers a physics-based starting point for passive underwater perception in autonomous underwater vehicles, robotic fish, and other bio-inspired systems.

# Vortices produce stereotyped whisker-bending signals

We investigated vortex encoding using three-dimensional whisker-flow simulations (*35*) and highly sensitive biomimetic whisker sensors (*31*) in a water channel (Fig. 1A, B, detailed in SM1 and SM2). Wakes were generated by one or two cylinders with circular, square, or triangular cross-sections. For two-cylinder configurations, the cross-stream spacing was varied from $1.1$ to $4.0$ cylinder diameters. The resulting vortex streets passed through a staggered nine-sensor whisker array with a 17 mm pitch (Fig. 1B). In simulation, we sampled the wake by placing the virtual array at nearly 2,000 downstream locations on a 10-mm grid, generating six-second bending records at each location (Fig. 1C–E). The simulations were one-way coupled: the wake was computed without the whiskers, and each whisker was modeled as a beam loaded by the local relative velocity through quasi-steady lift and drag coefficients (SM2 and SM6). The simulated whiskers therefore did not disturb the flow or one another, and their self-generated vortex-induced vibration was not modeled. To determine whether these simulated signal features persist in physical sensors, we experimentally reproduced 21 of these flow configurations across 33 sensor-array placements per configuration (Fig. 1B; data collection detailed in SM3 and SM4). The physical measurements include the flow–structure feedback that the simulations omit.

Although the instantaneous three-dimensional wake contained complex, fine-scale vortical structures (Fig. 1C), the whisker did not measure the flow at individual points along its span. Instead, like a cantilever beam, its base bending moment arose from the spanwise integration of the distributed hydrodynamic loading, with each contribution weighted by its distance from the base. This mechanical integration acts as a spatial filter: small-scale, spatially incoherent flow structures generate loads that partially cancel in the integral, whereas larger coherent vortices produce correlated loading over much of the whisker and therefore dominate the bending response. We therefore projected the flow along the whisker span using the same distance-dependent weighting that determines the measured base moment. This mechanically weighted projection suppressed fine-scale variations and revealed the coherent two-dimensional vortex cores that governed the bending signal (Fig. 1D).

We discovered that a vortex passing near a whisker produced a stereotyped, asymmetric temporal signature whose timing followed the motion of the vortex across the sensor (Fig. 1F). When a vortex passed close to a whisker center (e.g., sensor S6 in Fig. 1F), the lift signal (transverse deflection) rose gradually as the vortex approached, reached a maximum and then reversed rapidly to the opposite maximum as the core crossed the whisker, and decayed slowly as the vortex moved away. The same signature appeared later at downstream sensors (e.g., S7), with a time delay corresponding to vortex convection and a reduced amplitude caused by a larger offset from the vortex center. Conversely, for sensors near the wake centerline (e.g., S5), signals from the two counter-rotating branches of the vortex street overlapped, leaving a smoother, more symmetric oscillation.

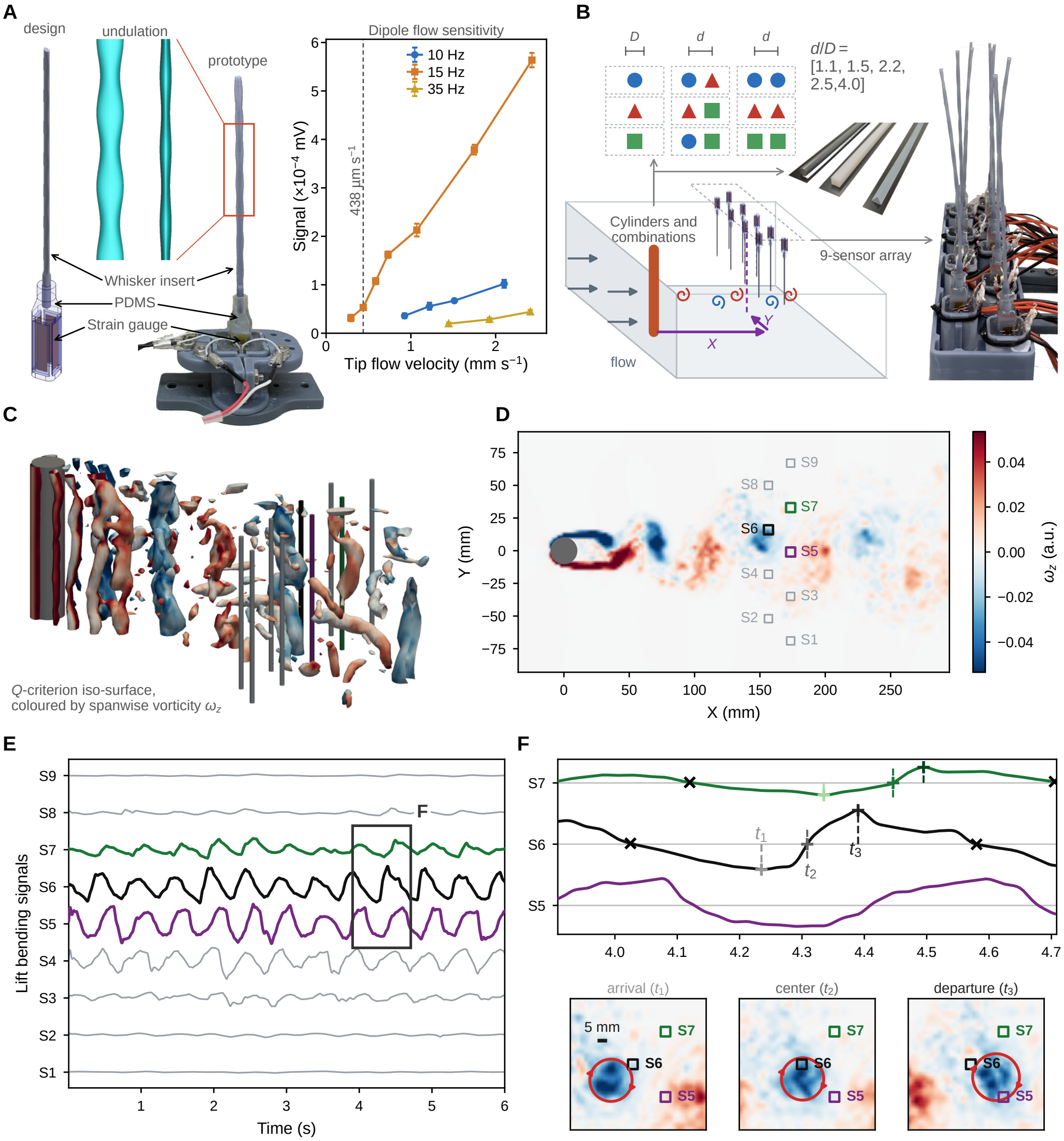

**Fig. 1. Passing vortices produce repeatable whisker-bending signatures.** **(A)** Geometry and prototype of the biomimetic seal-whisker sensor and its response to controlled oscillatory flows. **(B)** Computational and experimental configurations used to generate wakes with one or two circular, square, or triangular objects and measure them with a staggered nine-sensor whisker array. $D$ denotes the characteristic body dimension and $d$ the cross-stream spacing between two objects. **(C)** Instantaneous three-dimensional vortical structures from a representative simulation, with the whisker array positioned downstream. **(D)** Moment-weighted projection of the flow along the whisker span. Because forces acting farther from the whisker base contribute more strongly to the measured bending moment, this projection reveals the coherent vortex cores that dominate the sensor response. **(E)** Six-second lift-bending signals recorded across the nine-sensor array for the representative wake; three sensors are highlighted. **(F)** Expanded view of one vortex passage. The lift signal amplitude increases gradually to one extremum, reverses sharply as the vortex core crosses the whisker, and then decays after reaching an extremum of the opposite sign. The corresponding signature appears later at a downstream sensor (S7) because of vortex convection. Flow snapshots show the vortex position at the indicated times; the red circle marks the vortex-core boundary.

# Whisker waveforms physically encode vortex properties

The repeatable waveform arises because the whisker converts the spatial velocity structure of a convecting vortex into a temporal bending signal. To illustrate this mechanism, we first consider the Lamb–Oseen vortex model, an idealized vortex characterized by its core radius ($r_0$), circulation ($\Gamma$, representing the total swirl intensity), and direction of rotation (clockwise or counterclockwise). We use it as a kinematic description of the velocity field around a single vortex as it convects past the sensor. The disturbance caused by the whisker is neglected because the whisker is small relative to the vortex and its disturbance convects downstream. Fig. 2A shows the velocity field with an overlay of the tangential velocity profile, which is written as

$$v_\theta(r) = \frac{\Gamma}{2\pi r}\left(1 - e^{-r^2/r_0^2}\right) \qquad (1)$$

Near the vortex center the tangential velocity increases linearly with radial distance $r$, reaching the peak around the boundary of the core before decreasing with distance from the center at an ever-gentler rate, approaching the $\propto 1/r$ asymptotic line.

The whisker converts the spatial velocity profile of a passing vortex into a temporal bending-moment signal through its hydrodynamic interaction with the flow. With the whisker’s narrow side facing a steady current, the mean transverse force (lift) is essentially zero. As a vortex passes, the transverse component of the local velocity changes the effective angle at which the flow meets the whisker, generating a corresponding transient lift force (SM6) (*35*). The whisker’s flattened, undulated morphology suppresses self-generated vortex-induced vibration, allowing this externally induced response to emerge above a low-vibration baseline (*18*, *20*, *21*). Because lift follows the local angle of attack, the lift response was a direct trace of the transverse velocity profile of the vortex. We assembled bending signals from vortex passages across all the flow cases in both the fluid–structure interaction simulations and physical sensor measurements; each reproduced the characteristic shape of the velocity profile in its bending-moment waveform (Fig. 2B; see SM7 for the assembly method), demonstrating that the temporal signature of the lift signal was a robust physical feature. The physical sensors, which do disturb the flow and one another, reproduced the waveform of the one-way simulations, indicating that the neglected feedback does not change its shape.

The lift waveform encoded three vortex properties. First, as the vortex core crossed the whisker, the lift signal underwent a sharp flip between two extrema of opposite sign. The direction of this reversal (positive to negative or negative to positive) depended on the direction of vortex rotation, so clockwise and counterclockwise vortices produced oppositely oriented lift signatures (Fig. 2B). Second, the location of the two velocity extrema can be obtained analytically by first taking the derivative of Eq. 1 with respect to $r$ and then solving the resultant transcendental equation

$$\rho^{-2}\left[e^{-\rho^2}(1 + 2\rho^2) - 1\right] = 0, \qquad (2)$$

where $\rho = r/r_0$. Eq. 2 is solved numerically to yield $\rho = \pm 1.1209$. Using this relation, the core radius can be estimated from the measured time interval between the corresponding lift extrema ($\Delta t_{pp}$) and the vortex convection speed $U_c$ as

$$r_0 = \frac{1}{1.1209} r_p = \frac{1}{1.1209} \frac{\Delta t_{pp} U_c}{2}. \qquad (3)$$

Third, the amplitudes of the extrema reflect the vortex-induced velocity and follow from the same solution as $v_p = 0.6382\Gamma/(2\pi r_0)$. Therefore, combining the estimated core radius and peak velocity converted from measured lift yielded the vortex circulation (see SM6 for the conversion method) as

$$\Gamma = \frac{2\pi r_0 v_p}{0.6382}. \qquad (4)$$

When the whisker passes off-center, the apparent spacing between the extrema increases and therefore overestimates the core radius. However, the measured velocity amplitude decreases at the same time, causing the two errors to partially compensate and keeping the circulation estimate bounded (both errors quantified in SM5, see Table S4 and Fig. S4).

The drag waveform ($x$ deflection) provided complementary spatial information. Vortex-induced streamwise velocity either added to or opposed the mean flow, depending on which side of the whisker the vortex passed. A centered passage produced little streamwise perturbation and therefore an approximately flat drag signal. An off-center passage produced either a dip or a rise in drag. When combined with the known direction of vortex rotation, the concavity of this drag perturbation identified the passing side (Fig. 2C).

To quantify this physics-based decoding process, we converted the measured lift and drag bending moments into mechanically equivalent transverse and streamwise velocity profiles using a precomputed moment-to-velocity map (SM6). The resulting velocity profiles were then inverted using the analytical relationships between waveform features and vortex properties described above.

We evaluated these physical relationships against flow-field ground truth for 98 vortex passages drawn from 33 simulated wake configurations (SM7). The estimated vortex core radius agreed with ground truth with a correlation of $R^2 = 0.70$ and a median (P50) relative error of $14.3\%$ (Fig. 2D), while circulation gave $R^2 = 0.95$ with a median relative error of $16.9\%$ and a similar error profile (Fig. 2E). The lower $R^2$ for core radius reflects the narrower spread of core radii rather than a worse estimate: at a given relative error $R^2$ rises with the spread of the reference values, and its relative error is smaller than circulation’s from the 10th to the 90th percentile. The observed error follows the analytical prediction: errors decrease for vortices passing closer to the whisker center (Fig. S7B), and the $\mathbf{0.385}$ P90 error matched the theoretical $\mathbf{0.399}$ at $\mathbf{1.5}\boldsymbol{r_0}$ (SM5). The drag waveform classified the passing side with an accuracy of 0.967 (Fig. 2F).

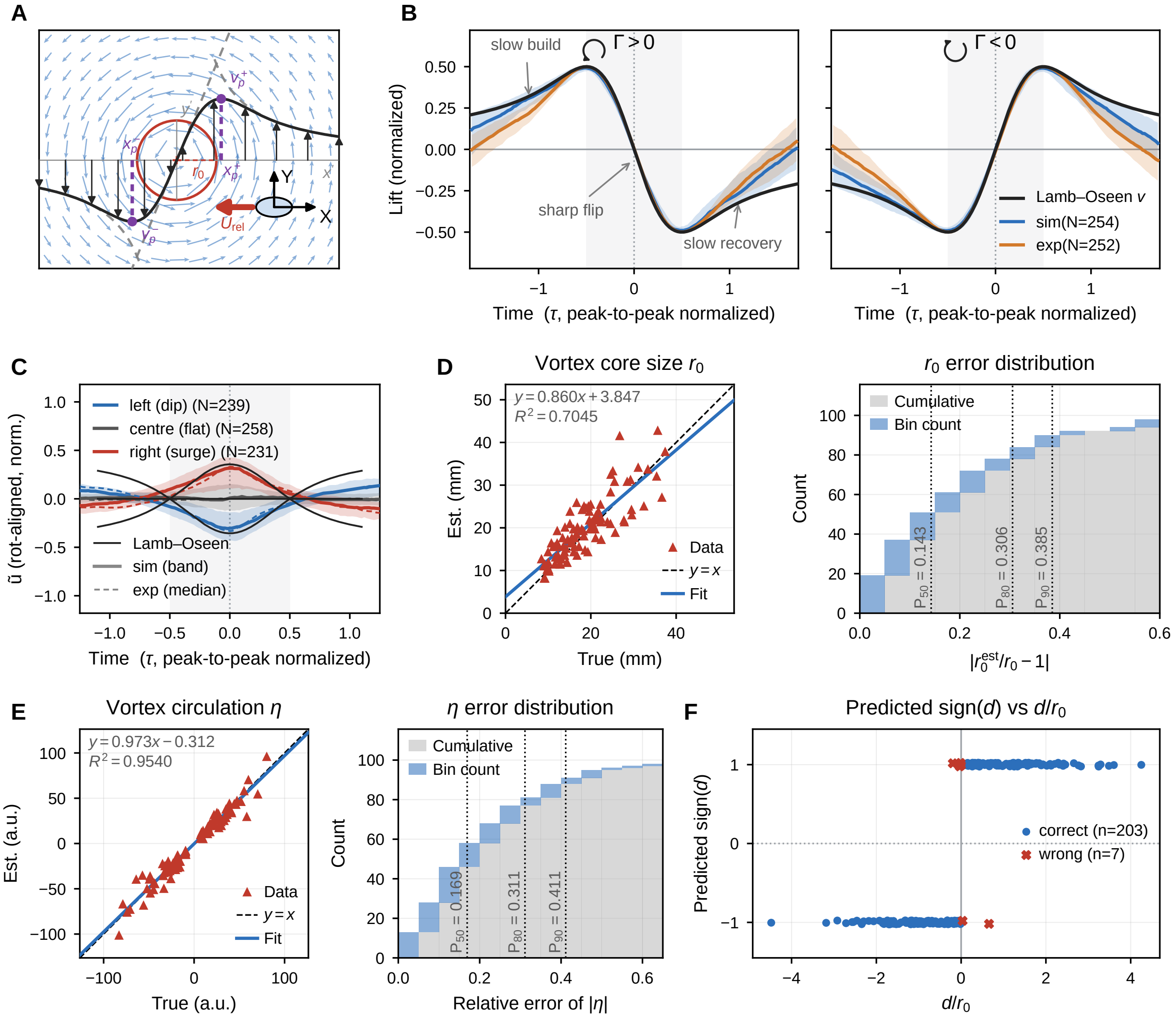

**Fig. 2. Whisker waveforms encode vortex properties through simple physical relationships. (A)** The Lamb-Oseen vortex flow field with overlaid tangential velocity profile. $\boldsymbol{r_0}$ is the core radius. In the whisker’s body-fixed frame (X-Y), the X-deflection corresponds to drag and the Y-deflection to lift; the red arrow denotes the relative velocity between whisker and vortex. The whisker traces a line through the field as the vortex passes. **(B)** Transverse velocity profile of the Lamb–Oseen vortex model overlaid with the ensembles of lift bending moments drawn from every simulation (33) and experimental (21) case, demonstrating the same waveform following the vortex velocity profile. The direction of the sharp reversal identifies vortex rotation; the spacing and amplitude of the extrema yield core radius and circulation. **(C)** The co-located drag waveform encodes the side on which the vortex passes relative to the whisker. The streamwise velocity profile of the Lamb-Oseen model is overlaid with whisker-inverted ensemble assembled similarly to (B). **(D, E)** Recovered versus flow-field-derived core radius (D) and circulation (E) for 98 vortex passages from 33 simulated wake configurations; insets show the relative-error distributions. **(F)** Recovered passing side using drag concavity (N=210). Errors occurred mainly for nearly centered passages, where the drag response is symmetric.

# Vortex-event representation enables real-time perception

We next applied these decoding principles to continuous whisker-array signals for real-time detection and reconstruction of individual vortex events (Fig. 3). The incoming bending moments were first converted into effective transverse and streamwise velocity signals using the calibrated moment-to-velocity map (SM6), and a causal detector then scanned them for the temporal signature of vortex passages (Fig. 3A, B). Each event was marked by a lift reversal, which timed the core crossing at a sensor and gave the rotation direction. The waveform features established in Fig. 2, the spacing and amplitude of the lift extrema and the associated drag perturbation, then yielded core radius, circulation, and passing side, while tracking the same event across upstream and downstream sensors gave the convection speed. Detections from neighboring whiskers were reconciled into a single vortex event; their agreement localized the vortex center to within approximately half the sensor spacing and corrected the core-radius bias caused by off-center passages. Each vortex was therefore represented by a compact event record of its properties. The extractor used only the signal received so far: at each perception update it was applied again to that record. Therefore, the most recent events were provisional and could be revised as more signal arrived. Details of the streaming extractor are in SM8.

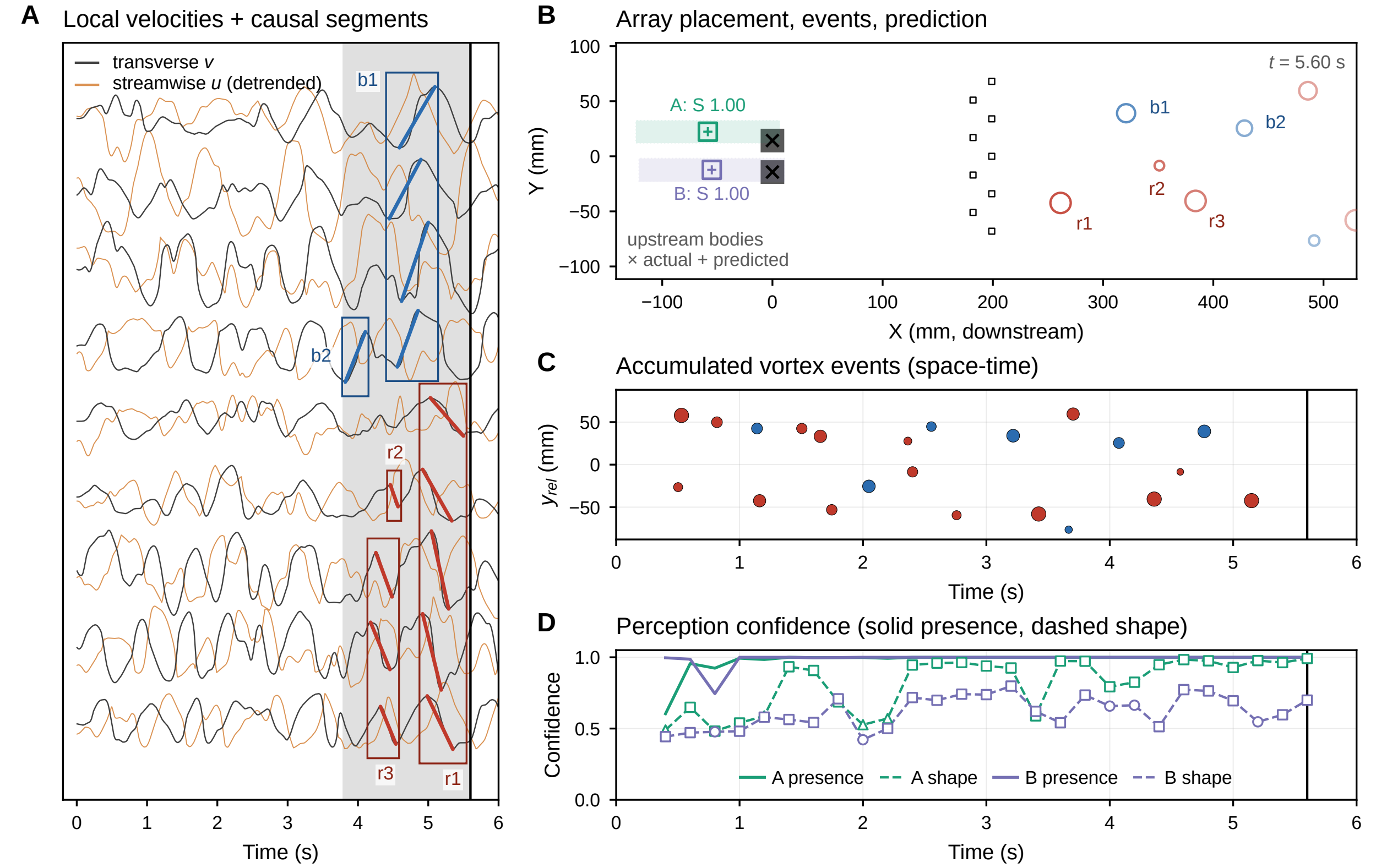

**Fig. 3. Vortex-event extraction enables continuous, real-time perception.** **(A)** Experimental sensor signals from the nine-sensor array. The colored boxes group the per-sensor detections reconciled into a single vortex event and the shaded window shows recently extracted vortices. **(B)** Detected vortices are advected downstream (blue and red rings, color denotes rotation sign) and used to estimate the shape and position of the upstream objects; shaded regions indicate positional uncertainty, and the label reports the predicted shape and presence confidence. **(C)** Vortex events extracted from the signal received up to the cursor, as supplied to the recurrent perception model. **(D)** Perception confidence at each $\mathbf{0.2}$-s update, computed from the events extracted from the signal received up to that update; the trace begins at the first update with a detected event. Markers on the shape curves give the predicted shape at each update (circle: C, square: S, triangle: T).

A sequence of vortex events provided a sparse representation of the wake history. Each event was embedded as a learned 64-dimensional feature vector and passed through a gated recurrent unit network whose state (width 96) accumulated evidence along the event sequence; at each update the network read the current event list from its start (SM9, Fig. 3C). Two output branches, one for each possible upstream object, predicted whether an object was present, its cross-sectional shape (circle, square, or triangle), and its position (Fig. 3B). The model was trained to report only objects whose wakes intersected the array: when two objects were separated enough in the cross-stream direction that their wakes stayed distinct, an array positioned to one side sensed only one of them, and the object whose wake did not reach the array was labeled absent even though it remained physically present upstream (Fig. S9).

We trained the recurrent model with cutoff augmentation, truncating the event list of every six-second window to a uniformly random fraction of its vortex events, redrawn for each example and epoch (SM9). The model therefore learned to predict from arbitrary event sequences and to refine those predictions as additional vortices arrived, rather than becoming calibrated only at the end of a six-second window. At test time, the events at each observation time were extracted from the signal received up to that time only (SM9). As illustrated in Fig. 3D, perception began with the first detected vortex and was updated every **0.2** s as the signal grew. In this example the first update with a detected event (**0.4** s) already placed both objects as present (presence **0.60** and **0.996**), and both stayed above **0.98** from **1.0** s onward; shape confidence built more slowly and fluctuated while recent events were still being revised, and both shapes were identified correctly.

We next quantified the perception capability enabled by vortex-event sensing across the full test datasets (Fig. 4). On the simulation test set, all perception metrics improved with increasing observation time, with the largest gains occurring during the first three seconds before approaching a plateau (Fig. 4A–E). This trend reflects the approximately periodic structure of a Kármán vortex street: early vortex events provide substantial new information about the upstream objects, whereas later events increasingly repeat the established wake pattern. The model inferred presence before identity: with only the first 0.5 s of signal, presence accuracy in the sensed wake region was 0.70 while shape accuracy for detected objects was only 0.34; after 1 s they were 0.83 and 0.49, rising to 0.94 and 0.83 after six seconds of accumulated wake information (Fig. 4A, D). The expected calibration error was 0.003, showing that predictions assigned higher confidence were more likely to be correct: at six seconds, accuracy among the most-confident 20% of predictions reached 1.0, against 0.83 over all present-object predictions (Fig. 4E).

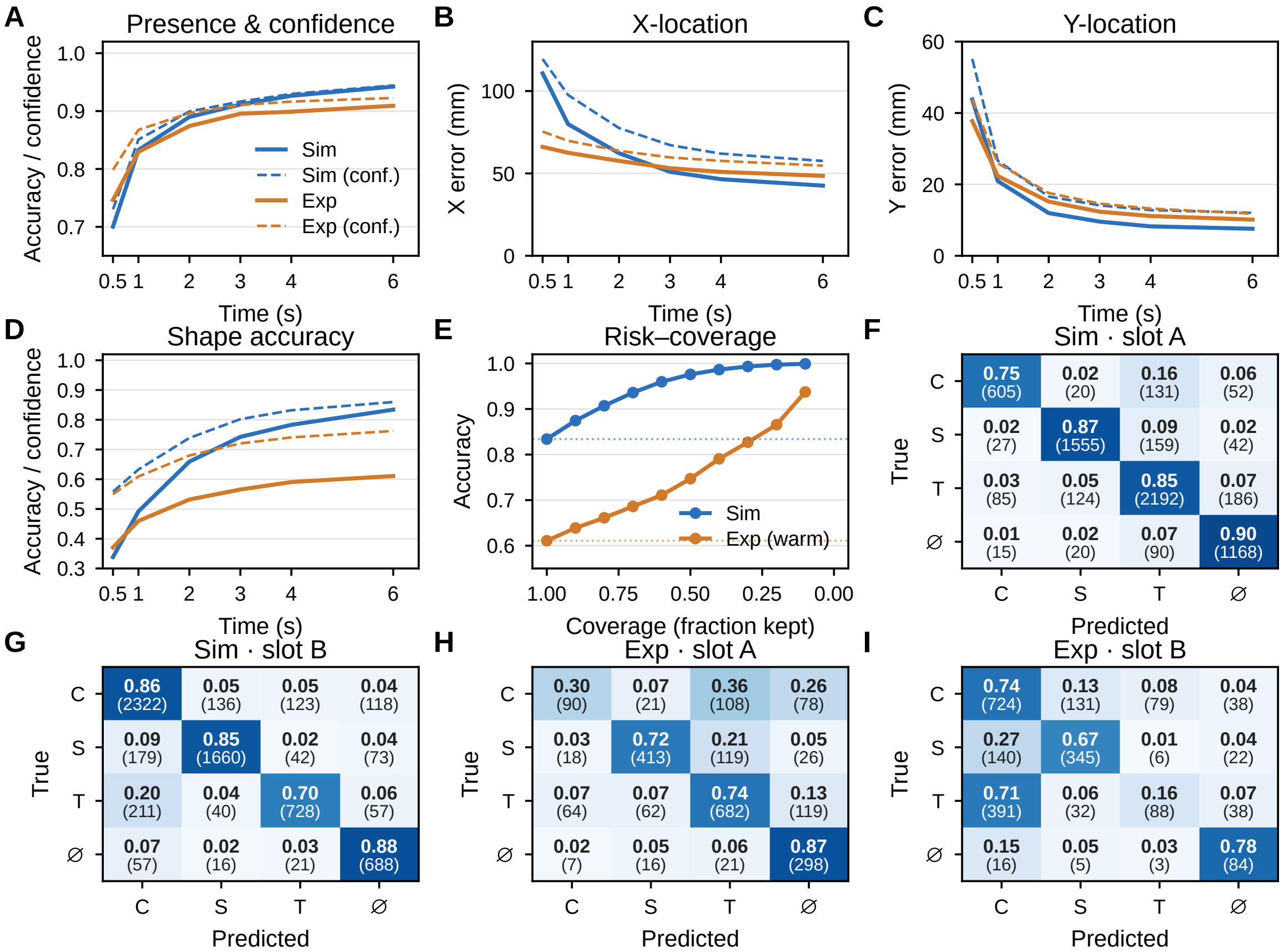

**Fig. 4. Perception improves as vortex events accumulate and transfers from simulation to physical sensors. (A–D)** Presence accuracy, streamwise localization error, cross-stream localization error, and shape accuracy as functions of observation time (cumulative window 0.5–6 s); at each time the events are extracted from the signal received up to that time only. Blue denotes simulation and orange denotes experimental results after fine-tuning the simulation-trained model; solid curves show accuracy or mean absolute error, and dashed curves show prediction confidence or estimated positional uncertainty. **(E)** Shape accuracy as predictions are restricted to the most-confident cases (risk–coverage), improving as fewer, higher-confidence predictions are kept. **(F, G)** Shape-confusion matrices for the simulation test set. **(H, I)** Corresponding matrices for the experimental dataset after simulation-to-experiment transfer (warm-start fine-tuning).

We next evaluated whether these simulation-based capabilities transferred to physical whisker sensors. The experimental and simulated signals exhibited the same characteristic vortex-induced bending patterns, with ensembles of $\approx \mathbf{250}$ vortex passages per domain following the same lift and drag waveforms across all $\mathbf{33}$ simulated and $\mathbf{21}$ experimental cases (Fig. 2B, C), enabling transfer of the learned event representation. Physical measurements, however, carried sensor drift and broadband structural vibrations absent from the simulations, so the experimental recordings were uniformly scaled to the simulation regime, detrended to remove baseline drift, and low-pass filtered to suppress the structural-vibration components (SM4 and SM8). Of four training strategies (direct transfer, experiment-only, fine-tuning, and combined training), fine-tuning gave the best overall performance (Table S7): measured against training on experimental data alone, it raised present-object shape accuracy from $\mathbf{0.56}$ to $\mathbf{0.61}$ and lowered the transverse position error from $\mathbf{11.5}$ to $\mathbf{10.1}$ mm and the streamwise error from $\mathbf{54.1}$ to $\mathbf{48.5}$ mm, while presence accuracy and the phantom-object rate were essentially unchanged.

This transfer preserved the key perception behaviors observed in simulation. Although confidence calibration degraded on physical sensors (expected calibration error $\mathbf{0.003}$ in simulation versus $\mathbf{0.145}$ on the real-sensor test set), the confidence ranking remained informative. After six seconds, the mean cross-stream position error was $\mathbf{10.1}$ mm with a spread of $\mathbf{\pm 11.8}$ mm ($\mathbf{4.1\% \pm 4.8\%}$ of the normalization range), whereas the streamwise error was $\mathbf{48.5}$ mm with a spread of $\mathbf{\pm 54.7}$ mm ($\mathbf{18.6\% \pm 21.0\%}$ of the normalization range) (Fig. 4B, C). Streamwise localization was harder because it depended on the gradual decay and dispersion of vortices during convection. Experimental shape accuracy reached 0.61, lower than in simulation, partly because the physical-sensor dataset was substantially smaller. Confidence nevertheless remained informative: restricting the analysis to the most-confident 20% of experimental predictions increased shape accuracy to 0.87 (Fig. 4E).

Most shape errors involved confusion between circular and triangular objects (Fig. 4F–I). Grouping circle and triangle into a single class raised the present-object shape accuracy from $\mathbf{0.61}$ to $\mathbf{0.78}$ on the physical sensors and from $\mathbf{0.83}$ to $\mathbf{0.89}$ in simulation. The model distinguished shapes through the recovered vortex properties and their temporal and spatial organization: core radius, circulation, cross-stream vortex spacing, and shedding frequency. Under the tested flow conditions, circular and triangular objects produced similar wake features, leaving only subtle temporal differences, which sensor noise, extraction uncertainty, and the limited experimental sample size further obscured. These errors therefore reflect the information available in the measured wakes under the present conditions rather than a limitation of the inference framework itself.

# Conclusions

We identify a physical encoding mechanism for whisker-inspired flow sensing: the bending response of a compliant whisker carries recoverable information about each passing vortex, namely its rotation, core radius, circulation, and passing side. Agreement among analytical theory, three-dimensional fluid–structure simulations, and physical sensor measurements demonstrates that these relationships arise from the mechanics of vortex–whisker interaction rather than from empirical correlations specific to a dataset.

This physical encoding provides a foundation for wake-level perception. Representing wakes as sequences of discrete vortex events compresses dense multichannel bending signals into compact, physically interpretable descriptions while preserving the hydrodynamic information required to infer the presence, position, and shape of upstream objects. Demonstration on physical whisker sensors shows that the proposed sensing framework operates directly from real-time whisker bending signals, opening a path toward passive underwater perception based on naturally occurring wake disturbances. These results were obtained for one or two bluff bodies of three cross-sectional shapes and one frontal width ($\mathbf{19.05}$ mm) at a single flow speed; future work could verify this approach for other shapes, sizes, and flow speeds.

These findings also bear on how pinniped whiskers sense flow: the same encoding should be present in the bending of a biological whisker, although whether seals make use of it has not been tested. The sensory role of vortex-induced vibration in biological whiskers remains unresolved. Previous studies have proposed that the self-induced vibration of an undulated (*38*) or smooth (*20*) whisker serves as a carrier signal, or that it is noise that the undulations suppress so that external disturbances can be detected (*20*, *26*), and that its growth (*39*) and systematic variation at larger angles of attack offer a further cue (*40*). Our results do not test these proposals. In our system the vortex properties remained recoverable after the vibration components were filtered out, so the encoding identified here does not rely on vortex-induced vibration. The encoding should also not depend on the undulations themselves: it follows from lift on a streamlined cross-section and the bending of a cantilever, and in our simulations the undulated geometry enters only through the force coefficients. The undulations instead keep self-induced vibration low, so the response to passing vortices is not masked. A smooth elliptical whisker may encode vortices in the same way but was not tested. More broadly, this work establishes a physical framework for vortex sensing, demonstrating how compliant whisker-like structures can mechanically transform complex fluid flows into compact, physically interpretable representations for passive perception in natural and engineered environments.

# References and Notes

1. G. Dehnhardt, B. Mauck, W. Hanke, H. Bleckmann, Hydrodynamic trail-following in harbor seals (Phoca vitulina). *Science* **293**, 102–104 (2001).
2. N. Schulte-Pelkum, S. Wieskotten, W. Hanke, G. Dehnhardt, B. Mauck, Tracking of biogenic hydrodynamic trails in harbour seals (Phoca vitulina). *Journal of Experimental Biology* **210**, 781–787 (2007).
3. Y. Krüger, W. Hanke, L. Miersch, G. Dehnhardt, Detection and direction discrimination of single vortex rings by harbour seals (Phoca vitulina). *Journal of Experimental Biology* **221**, jeb170753 (2018).
4. S. Wieskotten, G. Dehnhardt, B. Mauck, L. Miersch, W. Hanke, Hydrodynamic determination of the moving direction of an artificial fin by a harbour seal (Phoca vitulina). *Journal of Experimental Biology* **213**, 2194–2200 (2010).
5. S. Wieskotten, B. Mauck, L. Miersch, G. Dehnhardt, W. Hanke, Hydrodynamic discrimination of wakes caused by objects of different size or shape in a harbour seal (Phoca vitulina). *Journal of Experimental Biology* **214**, 1922–1930 (2011).

6. G. R. Spedding, Wake signature detection. *Annual Review of Fluid Mechanics* **46**, 273–302 (2014).

7. T. von Kármán, Über den Mechanismus des Widerstandes, den ein bewegter Körper in einer Flüssigkeit erfährt. *Nachrichten von der Gesellschaft der Wissenschaften zu Göttingen*, 509–517 (1911).

8. T. von Kármán, On the mechanism of the drag a moving body experiences in a fluid. *Progress in Aerospace Sciences* **59**, 13–15 (2013).

9. A. Roshko, “On the drag and shedding frequency of two-dimensional bluff bodies” (NACA Technical Note 3169, National Advisory Committee for Aeronautics, 1954).

10. B. Cantwell, D. Coles, An experimental study of entrainment and transport in the turbulent near wake of a circular cylinder. *Journal of Fluid Mechanics* **136**, 321–374 (1983).

11. C. H. K. Williamson, Vortex dynamics in the cylinder wake. *Annual Review of Fluid Mechanics* **28**, 477–539 (1996).

12. U. Fey, M. König, H. Eckelmann, A new Strouhal–Reynolds-number relationship for the circular cylinder in the range $47 < Re < 2 \times 10^5$. *Physics of Fluids* **10**, 1547–1549 (1998).

13. U. K. Müller, B. L. E. Van den Heuvel, E. J. Stamhuis, J. J. Videler, Fish foot prints: Morphology and energetics of the wake behind a continuously swimming mullet (Chelon labrosus Risso). *Journal of Experimental Biology* **200**, 2893–2906 (1997).

14. W. Hanke, C. Brücker, H. Bleckmann, The ageing of the low-frequency water disturbances caused by swimming goldfish and its possible relevance to prey detection. *Journal of Experimental Biology* **203**, 1193–1200 (2000).

15. H. Hyvärinen, Diving in darkness: Whiskers as sense organs of the ringed seal (Phoca hispida saimensis). *Journal of Zoology* **218**, 663–678 (1989).

16. G. Dehnhardt, B. Mauck, H. Bleckmann, Seal whiskers detect water movements. *Nature* **394**, 235–236 (1998).

17. C. D. Marshall, H. Amin, K. M. Kovacs, C. Lydersen, Microstructure and innervation of the mystacial vibrissal follicle-sinus complex in bearded seals, Erignathus barbatus (Pinnipedia: Phocidae). *The Anatomical Record Part A* **288A**, 13–25 (2006).

18. W. Hanke, M. Witte, L. Miersch, M. Brede, J. Oeffner, M. Michael, F. D. Hanke, A. Leder, G. Dehnhardt, Harbor seal vibrissa morphology suppresses vortex-induced vibrations. *Journal of Experimental Biology* **213**, 2665–2672 (2010).

19. A. Rinehart, V. Shyam, W. Zhang, Characterization of seal whisker morphology: Implications for whisker-inspired flow control applications. *Bioinspiration & Biomimetics* **12**, 066005 (2017).

20. L. Miersch, W. Hanke, S. Wieskotten, F. D. Hanke, J. Oeffner, A. Leder, M. Brede, M. Witte, G. Dehnhardt, Flow sensing by pinniped whiskers. *Philosophical Transactions of the Royal Society B* **366**, 3077–3084 (2011).

21. G. Liu, Q. Xue, X. Zheng, Phase-difference on seal whisker surface induces hairpin vortices in the wake to suppress force oscillation. *Bioinspiration & Biomimetics* **14**, 066001 (2019).

22. A. M. Kamat, X. Zheng, J. Bos, M. Cao, M. S. Triantafyllou, A. G. P. Kottapalli, Undulating seal whiskers evolved optimal wavelength-to-diameter ratio for efficient reduction in vortex-induced vibrations. *Advanced Science* **11**, 2304304 (2024).

23. C. T. Murphy, W. N. Martin, J. A. Franck, J. M. Lapseritis, “The other navy seals: Seal whiskers as a bio-inspired model for the reduction of vortex-induced vibrations” in *Recent Trends in Naval Engineering Research* (Springer, 2021), pp. 139–161.

24. J. B. Stocking, W. C. Eberhardt, Y. A. Shakhsheer, B. H. Calhoun, J. R. Paulus, M. Appleby, “A capacitance-based whisker-like artificial sensor for fluid motion sensing” in *2010 IEEE Sensors* (2010), pp. 2224–2229.

25. A. G. P. Kottapalli, M. Asadnia, H. Hans, J. M. Miao, M. S. Triantafyllou, “Harbor seal inspired MEMS artificial micro-whisker sensor” in *2014 IEEE 27th International Conference on Micro Electro Mechanical Systems (MEMS)* (2014), pp. 741–744.

26. H. R. Beem, M. S. Triantafyllou, Wake-induced “slaloming” response explains exquisite sensitivity of seal whisker-like sensors. *Journal of Fluid Mechanics* **783**, 306–322 (2015).

27. X. Zhang, X. Shan, T. Xie, J. Miao, H. Du, R. Song, Harbor seal whisker inspired self-powered piezoelectric sensor for detecting the underwater flow angle of attack and velocity. *Measurement* **172**, 108866 (2021).

28. G. Liu, Y. Jiang, P. Wu, Z. Ma, H. Chen, D. Zhang, Artificial whisker sensor with undulated morphology and self-spread piezoresistors for diverse flow analyses. *Soft Robotics* **10**, 97–105 (2023).

29. H. Dai, C. Zhang, H. Hu, Z. Hu, H. Sun, K. Liu, T. Li, J. Fu, P. Zhao, H. Yang, Biomimetic hydrodynamic sensor with whisker array architecture and multidirectional perception ability. *Advanced Science* **11**, 2405276 (2024).

30. P. Xu, J. Liu, B. Liu, Y. Li, H. Jin, Z. Mu, T. Guan, G. Xie, H. Wang, M. Xu, Deep-learning-assisted triboelectric whisker for near field perception and online state estimation of underwater vehicle. *Nano Energy* **129**, 110011 (2024).

31. B. Geng, Q. Xue, Z. Xu, W. Jiang, J. Sullo, C. Brunecz, J. Shang, X. Zheng, Biomimetic seal whisker sensors for high-sensitivity wake detection and localization. *Bioinspiration & Biomimetics* **20**, 036013 (2025).

32. B. Colvert, K. Chen, E. Kanso, Local flow characterization using bioinspired sensory information. *Journal of Fluid Mechanics* **818**, 366–381 (2017).

33. B. Colvert, M. Alsalman, E. Kanso, Classifying vortex wakes using neural networks. *Bioinspiration & Biomimetics* **13**, 025003 (2018).

34. M. Alsalman, B. Colvert, E. Kanso, Training bioinspired sensors to classify flows. *Bioinspiration & Biomimetics* **14**, 016009 (2019).

35. G. Liu, W. Jiang, X. Zheng, Q. Xue, Flow-signal correlation in seal whisker array sensing. *Bioinspiration & Biomimetics* **17**, 016004 (2022).

36. D. Bodaghi, Y. Wang, G. Liu, D. Liu, Q. Xue, X. Zheng, Deciphering the connection between upstream obstacles, wake structures, and root signals in seal whisker array sensing using interpretable neural networks. *Frontiers in Robotics and AI* **10**, 1231715 (2023).

37. H. Chang, Y. Mao, Y. Wang, Y. Lv, D. Yuan, Z. Song, J. He, FFT-CNN-based target recognition for a cantilevered seal whisker model. *Ocean Engineering* **339**, 122076 (2025).

38. C. T. Murphy, C. Reichmuth, W. C. Eberhardt, B. H. Calhoun, D. A. Mann, Seal whiskers vibrate over broad frequencies during hydrodynamic tracking. *Scientific Reports* **7**, 8350 (2017).

39. C. T. Murphy, W. C. Eberhardt, B. H. Calhoun, K. A. Mann, D. A. Mann, Effect of angle on flow-induced vibrations of pinniped vibrissae. *PLoS ONE* **8**, e69872 (2013).

40. B. Geng, X. Zheng, Q. Xue, Single degree of freedom vortex induced vibration of undulatory seal whiskers at low Reynolds number and various angles of attack: A computational fluid dynamics study. *Physics of Fluids* **36**, 091920 (2024).

41. G. D. Weymouth, B. Font, WaterLily.jl: A differentiable fluid simulator in Julia with fast heterogeneous execution. *arXiv preprint arXiv:2304.08159*, doi: 10.48550/arXiv.2304.08159 (2023).

42. H. Lamb, *Hydrodynamics* (Cambridge University Press, ed. 6, 1932).

43. K. Cho, B. van Merrienboer, C. Gulcehre, D. Bahdanau, F. Bougares, H. Schwenk, Y. Bengio, Learning phrase representations using RNN encoder–decoder for statistical machine translation. *arXiv preprint arXiv:1406.1078*, doi: 10.48550/arXiv.1406.1078 (2014).

44. A. Kendall, Y. Gal, What uncertainties do we need in Bayesian deep learning for computer vision? *Advances in Neural Information Processing Systems* **30** (2017).

45. C. Guo, G. Pleiss, Y. Sun, K. Q. Weinberger, “On calibration of modern neural networks” in *Proceedings of the 34th International Conference on Machine Learning (PMLR 70)* (2017), pp. 1321–1330.

# Acknowledgments

We thank Dr. Thomas McKenna, Program Officer of the Office of Naval Research (ONR), for support and guidance throughout this project. We thank the Research Computing at the Rochester Institute of Technology for providing computational resources and support. The computation was also supported in part by Expanse supercomputer at the San Diego Supercomputer Center (SDSC) through ACCESS allocation CTS180004.

We used Claude Code (Anthropic), running the Claude Sonnet 4.6, Opus 4.8, Opus 5, and Fable 5 models, as an AI assistant during this work, for developing the analysis and visualization code and for drafting and revising manuscript text. Its use in code that affects reported results is detailed in SM10. All AI-assisted output was reviewed and verified by the authors.

**Funding:** This work was supported by the ONR project “A Novel Seal-Whisker-Inspired Cyber-Physical Hydrodynamic Sensing System for Complex Flow Detection, Perception and Tracking” (to X.Z., grant N00014-24-1-2023) and in part by the National Science Foundation CAREER award to Q.X. titled “Hydrodynamic Sensing Mechanism of Seal Whisker” (grant 2327204).

**Author contributions:** X.Z. conceived and supervised the project. B.G. designed and fabricated the whisker sensors, performed simulations and dataset curation, and implemented the vortex extractor and neural network model. B.G., Q.X. and X.Z. performed theoretical and data analysis. S.V., S.S., and J.S. performed water tunnel experiments and sensor data collection. All the authors contributed to the writing of the paper.

**Competing interests:** The authors declare that they have no competing interests.

**Data, code, and materials availability:** All data needed to evaluate the conclusions in the paper are present in the paper or the supplementary materials. The analysis and model code, the whisker-array bending signals for all 33 simulated and 21 experimental configurations, the extracted vortex-event streams, the spanwise-reduced CFD flow frames, and the trained model weights have been deposited at Zenodo and will be made publicly available with a DOI upon publication. That archive regenerates every figure and table in the paper. The full time-resolved three-dimensional CFD fields (approximately 500 GB) can be generated from the deposited code and inputs. They are available from the corresponding authors on request.

# List of Supplementary Materials

Materials and Methods

Figs. S1 to S10

Tables S1 to S7

References (41–45)

# Materials and Methods

## 1. Biomimetic whisker sensor array

We developed a highly sensitive biomimetic whisker sensor by embedding metal-foil strain gauges inside PDMS (*31*). The sensor detected a dipole flow velocity typically down to 438 µm/s, approaching the 245 µm/s (at 50 Hz, the frequency of best sensitivity) reported for the harbor seal (*16*). It also detected the shedding frequency of a 1.9-cm-diameter circular cylinder up to 38 cm at 5.28 cm/s uniform flow speed. Each sensor had two strain-gauge channels to sense the bending in two directions. We built a staggered 9-sensor array using the same process and calibrated each channel by in-air bending tests; the per-channel bending sensitivities are listed in Table S1 (overall mean $0.036 \pm 0.008$ mV/°).

We used custom data-acquisition circuits based on the HX711 ADC chip, aggregated by an Arduino Mega 2560, to collect the array signals; all 18 channels (two per sensor) were sampled at 80 Hz.

The whiskers were 3D-printed straight elliptical cylinders whose major and minor semi-axes undulated a half-wavelength out of phase along the shaft. The whisker shape was set by five parameters (Table S1 of (*31*)): the semi-major and semi-minor axes at the node plane ($a = 1.575$ mm, $b = 0.534$ mm), the semi-major and semi-minor axes at the saddle plane ($k = 1.248$ mm, $l = 0.657$ mm), and the undulation wavelength ($\lambda = 10.33$ mm). The semi-major $m(z)$ and semi-minor $n(z)$ axes varied sinusoidally along the shaft coordinate $z$,

$$m(z) = \frac{a+k}{2} + \frac{a-k}{2}\cos\left(\frac{2\pi z}{\lambda}\right), \qquad n(z) = \frac{b+l}{2} + \frac{b-l}{2}\cos\left(\frac{2\pi z}{\lambda}\right). \qquad (S1)$$

The printed models spanned seven wavelengths for a total length of $72.4$ mm. The material had density $1.05$–$1.25$ $g/cm^3$ and flexural modulus $1500$–$2100$ MPa (mean $1800$ MPa), giving a flexural stiffness of $1.8$–$2.9 \times 10^{-3}$ $Pa·m^4$ about the minor axis and $3.4$–$5.0 \times 10^{-4}$ $Pa·m^4$ about the major axis.

Table S1. Per-channel bending sensitivity of the nine-sensor array (mV/°). Overall: min 0.027, max 0.048, mean 0.036, standard deviation 0.008.

| Sensor | 1 | 2 | 3 | 4 | 5 | 6 | 7 | 8 | 9 |
|---|---|---|---|---|---|---|---|---|---|
| Ch1 | 0.042 | 0.035 | 0.036 | 0.048 | 0.027 | 0.042 | 0.032 | 0.037 | 0.043 |
| Ch2 | 0.036 | 0.036 | 0.035 | 0.047 | 0.030 | 0.036 | 0.033 | 0.039 | 0.035 |

# 2. Whisker-flow interaction simulation

We developed a one-way FSI simulation framework to collect whisker bending signals in simulated cylinder wakes (*35*). The wake flow is simulated first and its full three-dimensional time history stored; the whiskers’ dynamic response is then computed on that fixed flow. At each instant the flow load on a whisker is a lumped force applied at the center of each single-wavelength segment, evaluated from the local relative velocity and angle of attack through the whisker’s mean drag and lift coefficients pre-computed from single-whisker-segment CFD simulations (*35*); as the whisker bends, its position and velocity are updated to recompute the load. The coupling is one-way: the whisker’s presence and motion do not feed back on the flow. Vortex-induced self-vibration is also neglected, justified by the strong VIV suppression of the undulated morphology (*21*). The root bending moments are recorded in the whisker’s local frame (Fig. 2A) as two signals per whisker: the inline (drag) and transverse (lift) components.

This framework differs from (*35*) in one respect: the whiskers are modeled with beam finite elements. Each whisker spans seven undulation wavelengths ($72.4$ mm) and is discretized into 35 B32R (three-node quadratic) beam elements over 71 nodes, with cross-sections that follow the local undulation profile $m(z)$, $n(z)$ (Fig. S1). The root node is fully clamped and the tip is free, and the per-wavelength lumped flow force is applied at the node at each wavelength center (seven loading points). The equations of motion are integrated implicitly with geometric nonlinearity and Rayleigh damping over a $6$ s window, with the root section forces written every $5$ ms ($200$ Hz). The implementation uses the open-source finite-element package CalculiX (version 2.22).

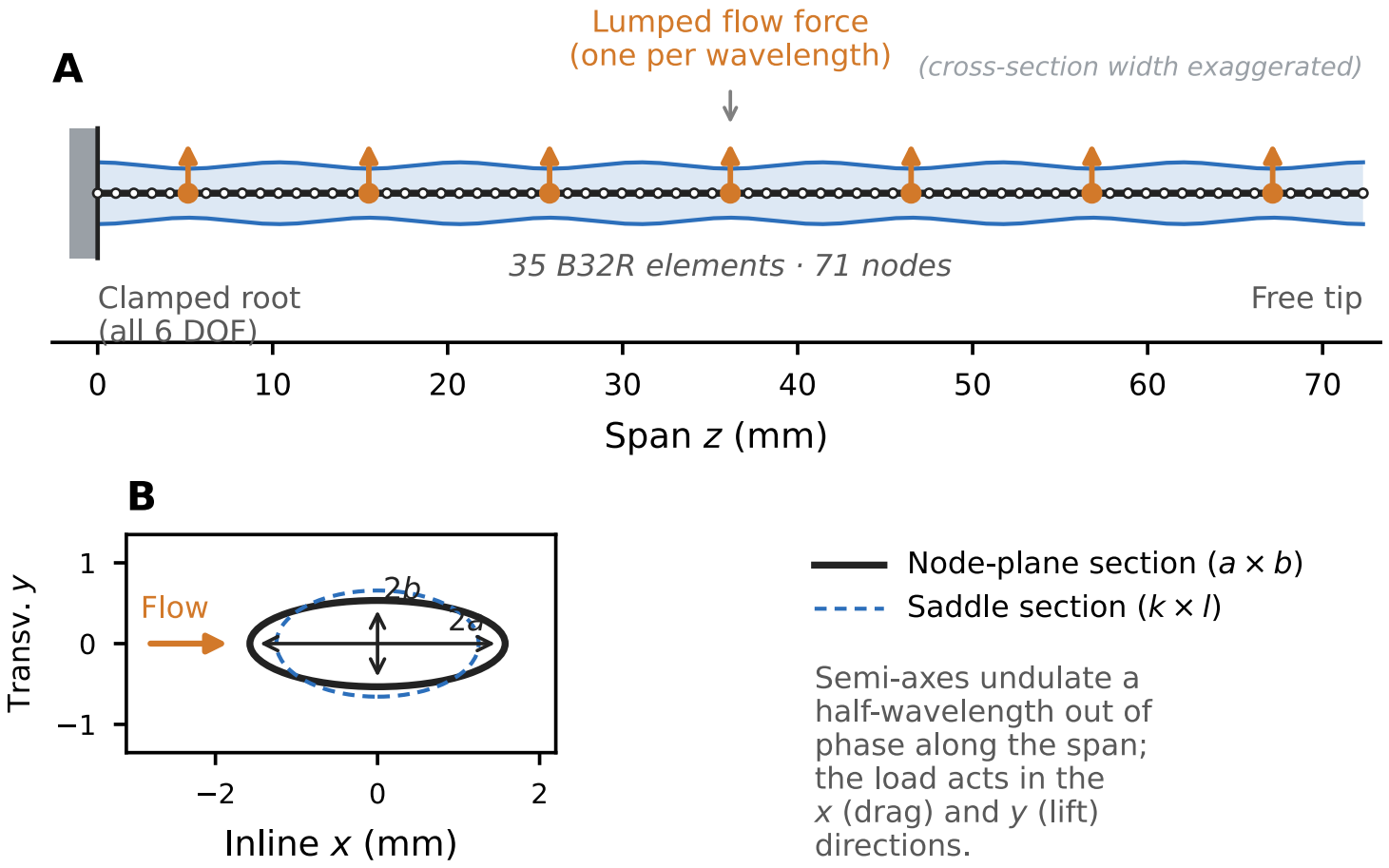

**Fig. S1. Beam finite-element model of the whisker. (A)** Each whisker is discretized into 35 three-node quadratic (B32R) beam elements (71 nodes) along its $72.4$ mm, seven-wavelength span, shown in the inline ($x$–$z$) plane; the root node is fully clamped (all six degrees of freedom) and the tip is free. At each time step the local hydrodynamic load is lumped onto the node at the center of every wavelength (seven loading points, orange). **(B)** The elliptical cross-section undulates along the span: the semi-major ($a$, $k$ at the node and saddle planes) and semi-minor ($b$, $l$) axes vary a half-wavelength out of phase, shown for the node plane (solid) and saddle plane (dashed). The undulating cross-section is modeled using beam sections. The whisker is held with its narrow side to the flow; the lumped load has an inline (drag, $x$) and a transverse (lift, $y$) component.

# 3. Water tunnel experiments

The wake experiments were run in the recirculating free-surface water tunnel (Rolling Hills Research Corp) of the Hydrodynamics Laboratory at the University of Rochester. The same facility was used for the single-sensor wake-detection tests in (*31*). The test section is $60$ in ($1.52$ m) long with a $15 \times 20$ in ($0.38 \times 0.51$ m) cross-section; the free-stream speed was calibrated before the experiments.

The wake-generating objects were circular, square, and triangular cylinders of equal frontal width $D = 0.75$ in ($19.05$ mm), mounted vertically over the free surface with about $12$ in of span submerged. The whiskers were placed with the narrow side facing the flow. For the perception dataset one or two such objects were placed upstream at a free-stream speed of $18.48$ cm/s, corresponding to a cylinder Reynolds number of $\approx 3500$. The two-body cases used crossflow spacings of $1.5$, $2.5$, and $4.0\,D$. The staggered nine-sensor array was traversed through each wake over a grid of downstream stand-off distances and lateral shifts (spanning $\pm 10$ cm), recording all $18$ channels at each position for about 60 seconds.

# 4. Whisker-vortex interaction data collection

The perception data spanned 33 wake geometries: the three single objects (circle, square, triangle) and the six two-body shape combinations, each at five crossflow spacings (Table S2). All 33 were realized in simulation; the water-tunnel experiment (SM3) reproduced 21 configurations, including the three single objects and all six combinations at three of the five spacings (1.5, 2.5, and 4.0 $D$).

Table S2. Flow cases. For each two-body shape combination (columns) at crossflow body–body spacing $s/D$ (rows): **S** = simulated only, **S,E** = collected in both simulation and the water-tunnel experiment. The three single objects (C, S, T) were likewise collected in both.

| $s/D$ | C–C | C–S | C–T | S–S | S–T | T–T |
|---|---|---|---|---|---|---|
| 1.1 | S | S | S | S | S | S |
| 1.5 | S,E | S,E | S,E | S,E | S,E | S,E |
| 2.2 | S | S | S | S | S | S |
| 2.5 | S,E | S,E | S,E | S,E | S,E | S,E |
| 4.0 | S,E | S,E | S,E | S,E | S,E | S,E |

The wake flows were computed with the WaterLily solver (*41*) (version 1.2.0). The uniform inflow was set to $u_\infty = 18.48$ cm/s, matching the free-stream speed of the experiments; the Reynolds number was set to about $3100$. The Cartesian domain was $1536 \times 1024 \times 192$ cells at a uniform $0.5$ mm resolution ($768 \times 512 \times 96$ mm). A symmetry condition was applied at the side boundaries and an outflow condition at the downstream outlet. Flow fields were saved on a coarser $2 \times 2 \times 4$ mm grid to reduce storage, and only after the vortex shedding was well past its initial transient (nondimensional time $> 300$). The grid resolved the cylinders with 38 cells across the body width $D$ in a $40D \times 27D \times 5D$ domain. Wake resolution was verified against the shedding frequency rather than by mesh refinement. For each single-body case the Strouhal number $St = f_s D/u_\infty$ was taken from the spectral peak of the computed lift coefficient and compared with the whisker-array measurement in the water tunnel at matched free-stream speed (Table S3); simulation and experiment agreed to within $4\%$ for all three bodies. The simulated circular cylinder sat within $1.3\%$ of the value $0.210$ given by the Fey correlation at the simulation Reynolds number (*11*, *12*). The vortex cores resolved in the wake ($r_0 \approx 10$–40 mm) span 20–80 cells.

Table S3. Shedding-frequency validation of the single-body wakes. $St = f_s D/u_\infty$, with $D = 19.05$ mm the frontal width common to all three bodies and $u_\infty = 18.48$ cm/s. The simulated wake value is the spectral peak of the computed lift coefficient over $39$–$62$ shedding cycles; the simulated whisker value is the same quantity from the simulated whisker lift signals. The difference compares the simulated wake with the measurement.

| body | simulation (wake, $C_L$) | simulation (whisker) | experiment (whisker) | difference |
| --- | --- | --- | --- | --- |
| circle | 0.207 | 0.208 | 0.200 | +3.9% |
| square | 0.130 | 0.126 | 0.132 | −0.8% |
| triangle (apex upstream) | 0.204 | 0.198 | 0.210 | −3.1% |

Fig. S2 shows the simulated wakes for all 33 geometries at one common flow instant, arranged by shape combination and body–body spacing. Across a row, the two wakes merge into a single wake at the closest spacing and separate into two distinct vortex streets as the objects move apart; down the rows, the object shape sets the character of each street. This wake structure underlies the placement labeling below: which objects an array placement senses depends on how far each wake reaches.

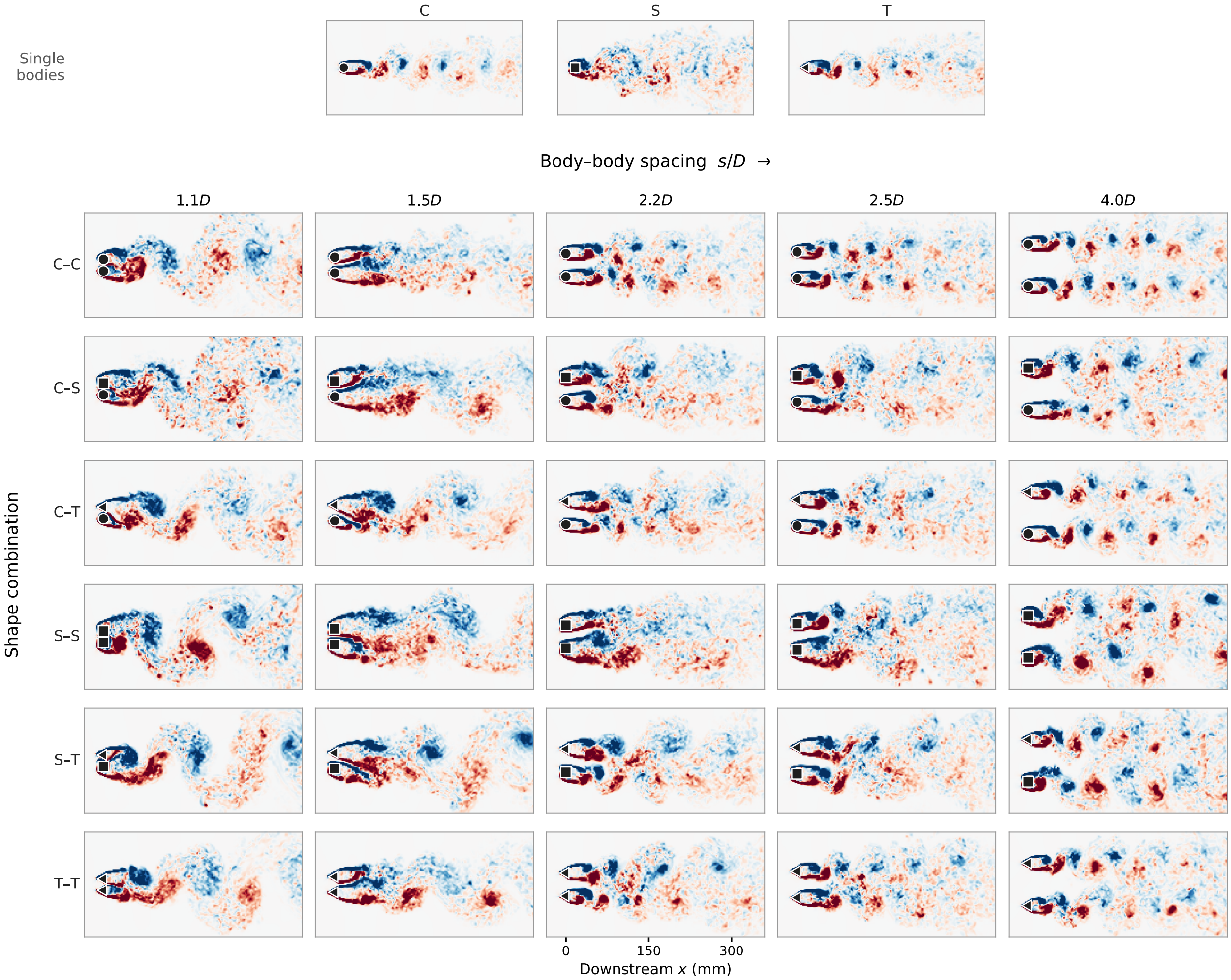

**Fig. S2. Simulated wake geometries: shape and body–body spacing.** $z$-vorticity (spanwise) of the $z$-weighted mean flow of all 33 simulated cases at one common flow instant, on a shared color scale. Rows are the six two-body shape combinations (circle C, square S, triangle T), columns the five crossflow body–body spacings $s/D$. Across a row the two wakes merge into one at the closest spacing ($1.1\,D$) and separate into two distinct vortex streets as the objects move apart ($4.0\,D$); down the rows the object shape sets the street character (shedding strength, wake width, formation length). The detached header strip shows the three single objects for reference (not on the spacing axis). Objects are drawn to scale (frontal width $D = 19.05$ mm; triangle apex upstream).

The location of an array placement in the wake referred to the center of the array with the nine whiskers sitting around it on the staggered grid (Fig. S3A). For each simulated wake the array was stepped over a $53 \times 37$ grid of placements at $10$ mm spacing, from $1.8$ to $29\,D$ ($35$ to $555$ mm) downstream and within $\pm 9.5\,D$ ($\pm 181$ mm) of the wake centerline, giving 1961 placements per case (Fig. S3B). At each placement the 18 bending-moment signals (Fig. 1E) were recorded for six seconds at $200$ Hz. In the experiment each configuration was sampled at eleven lateral offsets ($\pm 100$ mm in $20$ mm steps) crossed with three array stand-off distances ($33$ placements), with signals recorded at $80$ Hz for $60$ s (Fig. S3C). The stand-offs were $10$, $15$, and $20\,D$ for 19 of the 21 configurations; the single circle was sampled at $6.3$, $10$, and $20\,D$ instead, and the single square at $10$ and $15\,D$ only ($22$ placements), for $682$ experimental placements in all.

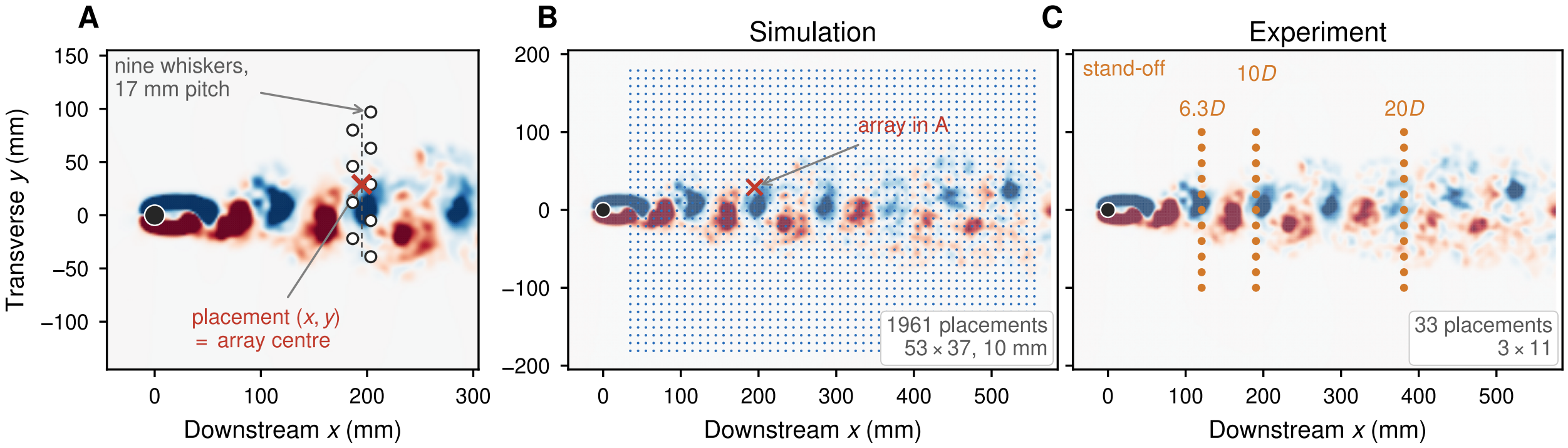

**Fig. S3. Sampling the wake with the whisker array.** The single circular cylinder, as an example: spanwise $z$-vorticity at one flow instant, object drawn to scale at the origin. **(A)** One array placement. The nine whiskers (white circles; $17$ mm transverse pitch, staggered $\pm 8.5$ mm in $x$) sit around the placement point (red cross). **(B)** The simulation grid: 1961 placements per case, $53 \times 37$ at $10$ mm spacing, covering $35$–$555$ mm downstream and $\pm 181$ mm across the wake. The cross marks the placement drawn in **A**. **(C)** The water-tunnel grid for the same wake: eleven lateral offsets at each of three array stand-off distances ($6.3$, $10$, and $20\,D$ for this configuration; $10$, $15$, and $20\,D$ for most others), $33$ placements. **B** and **C** share axes.

Because the encoding and the perception models were built on the simulation, the real recordings were conditioned into the simulation’s regime before downstream processing. Each experimental recording was converted from voltage to bending moments using the per-sensor calibration (Table S1) after subtracting the overall mean. It was then scaled by a uniform amplitude factor to the simulation range and resampled from $80$ to $200$ Hz (the simulation rate).

# 5. The vortex model and the analytic inversion

We consider the Lamb–Oseen vortex model (*42*) for individual wake vortices. The tangential velocity at radius $r$ from the center is

$$v_\theta(r) = \frac{\Gamma}{2\pi r}\left(1 - e^{-r^2/r_0^2}\right), \qquad (S2)$$

with circulation $\Gamma$ and core radius $r_0$. Normalizing the distance using $r_0$ and velocity using $\frac{\Gamma}{2\pi r_0}$, the tangential velocity can be written in a dimensionless form as

$$\hat{v}_\theta(\rho) \equiv \frac{2\pi r_0}{\Gamma}\, v_\theta = \frac{1}{\rho}\left(1 - e^{-\rho^2}\right), \qquad (S3)$$

where $\rho = r/r_0$ is the radius in core units. To get the peak velocity, we take the derivative $d\hat{v}_\theta/d\rho = 0$, namely

$$\rho^{-2}\left[e^{-\rho^2}(1 + 2\rho^2) - 1\right] = 0. \qquad (S4)$$

The peak radius is obtained by solving the transcendental condition

$$e^{-\rho^2}(1 + 2\rho^2) = 1 \qquad (S5)$$

numerically to get the nontrivial root $\rho_p = 1.1209$. The dimensionless velocity $\hat{v}_\theta$ evaluates to $0.63817$ at the peak location, giving peak amplitude $v_p = 0.63817\frac{\Gamma}{2\pi r_0}$. Given Eq. S5 and the peak amplitude above, the core radius and circulation of a vortex can be determined by sampling the velocity along a line through the center to get the peak velocity location $r_p$ and amplitude $v_p$. Then it follows that $r_0 = r_p/1.1209$ and

$$\Gamma = \frac{2\pi r_0}{0.63817} v_p. \qquad (S6)$$

This concludes the basic spatial structure of the axisymmetric vortex flow field and the core part of the corresponding inversion algorithm which computes the vortex parameters from the peak properties directly. Generally, however, whiskers do not pass a vortex head-on through the center. Since the offset is not known a priori, we use the same inversion for all cases. To quantify the error due to the offset, now we consider a general case where a whisker travels at constant speed through a vortex along the line $y = d$, with the origin at the vortex center and the $x$-axis along the motion. The vortex velocity is decomposed into the streamwise velocity

$$v_x(x) = -\frac{\Gamma}{2\pi} \frac{d}{x^2 + d^2} \left(1 - e^{-(x^2+d^2)/r_0^2}\right) \qquad (S7)$$

and the transverse velocity

$$v_y(x) = \frac{\Gamma}{2\pi} \frac{x}{x^2 + d^2} \left(1 - e^{-(x^2+d^2)/r_0^2}\right). \qquad (S8)$$

The transverse component $v_y$ (the lift cue) is odd in $x$. Its slope sign at the crossing equals the sense of rotation (sign of $\Gamma$). The streamwise component $v_x$ (the drag cue) is even in $x$ and carries the prefactor $d$. For a head-on pass ($d = 0$) it vanishes, leaving a flat drag signal by the free-stream speed. For an off-center pass, it either adds to or subtracts from the free-stream speed depending on the sign of $d$ (the side). Therefore, the concavity of the streamwise velocity, together with the sense of rotation, encodes the passing side of the vortex.

The velocity components can be normalized in the same way as Eq. S3 using $r_0$. With $\xi = x/r_0$ and $D = d/r_0$, the transverse component is

$$v_y = \frac{\Gamma}{2\pi r_0} \frac{\xi}{\xi^2 + D^2} \left[1 - e^{-(\xi^2+D^2)}\right] \triangleq \frac{\Gamma}{2\pi r_0} \, g(\xi; D), \qquad (S9)$$

where $g(\xi; D)$ is the dimensionless shape factor. $g$ reduces to the same nondimensional form Eq. S3 with $D = 0$. The location ($\xi_p$) and amplitude of the peak $g_p$ are functions of $D$. Taking the derivative $\partial g/\partial \xi = 0$ gives

$$(\xi^2 + D^2)(1 - e^{-u}) + 2\xi^2(u\,e^{-u} - 1 + e^{-u}) = 0, \qquad (S10)$$

with $u = \xi^2 + D^2$. This is again transcendental, and when $D = 0$ it reduces to the condition Eq. S5 above, thus $\xi_p(0) = \rho_p = 1.1209$. Solved numerically, the peak location $\xi_p(D)$ and its amplitude $g_{\max}(D)$ drift off their head-on values as the pass moves off-center (Table S4).

For an off-center pass the fixed head-on factor overestimates the core radius by $r_{0,\text{est}}/r_0 = \xi_p(D)/\xi_p(0)$, while the peak amplitude is correspondingly underestimated, by $g_{\max}(D)/g_{\max}(0)$. The two errors enter the circulation multiplicatively, giving

$$\frac{\Gamma_{\text{est}}}{\Gamma} = \frac{\xi_p(D)\,g_{\max}(D)}{\xi_p(0)\,g_{\max}(0)}. \qquad (S11)$$

In the point-vortex limit ($u = \xi^2 + D^2 \gg 1$, i.e., the whisker stays well outside the core) the Gaussian factor saturates, $1 - e^{-u} \to 1$. The shape factor reduces to

$$g(\xi; D) \to \frac{\xi}{\xi^2 + D^2}, \qquad (S12)$$

whose peak is at $\xi_p = D$ with $g_{\max} = 1/(2D)$, hence the product $\xi_p\,g_{\max} = 1/2$ is independent of $D$. Across the full profile, the product $\xi_p\,g_{\max}$ runs from $0.715$ at $D = 0$ to $0.5$ as $D \to \infty$, thus in theory the naive estimate stays bounded in $[0.70\,\Gamma,\ \Gamma]$ for every offset (Table S4 and Fig. S4).

Table S4. Numerical solution of the lift-peak condition $\partial g/\partial \xi = 0$ versus normalized passing distance $D = d/r_0$: the peak location $\xi_p$ (in core units), the core-radius over-read $r_{0,\text{est}}/r_0$, the peak lift amplitude $g_{\max}$, and the recovered circulation $\Gamma_{\text{est}}/\Gamma$.

| $D$ | $\xi_p$ | $r_{0,\text{est}}/r_0$ | $g_{\max}$ | $\Gamma_{\text{est}}/\Gamma$ |
| --- | --- | --- | --- | --- |
| 0.0 | 1.121 | 1.00 | 0.638 | 1.000 |
| 0.5 | 1.158 | 1.03 | 0.580 | 0.939 |
| 1.0 | 1.290 | 1.15 | 0.451 | 0.812 |
| 1.5 | 1.569 | 1.40 | 0.330 | 0.724 |
| 2.0 | 2.005 | 1.79 | 0.250 | 0.701 |
| $\to \infty$ | $\to D$ | $\to \infty$ | $\to 1/2D$ | 0.699 |

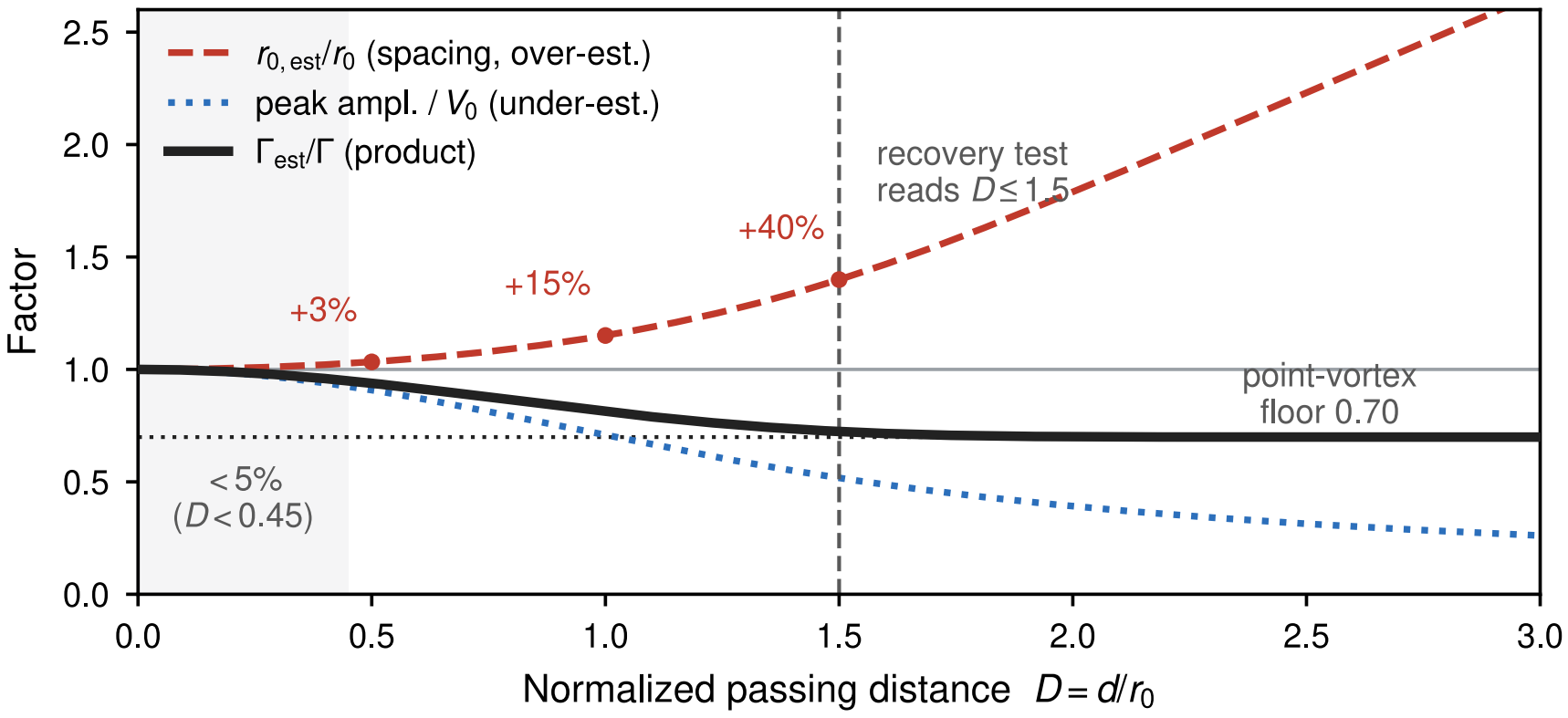

**Fig. S4. Off-center error quantification of the naive core radius and circulation reading.** When vortices pass off-center ($D = d/r_0$), the fixed head-on factor over-reads the core radius (red, dashed; $+3$, $+15$, $+40\%$ at $D = 0.5, 1.0, 1.5$) while the peak lift amplitude under-reads the swirl velocity (blue, dotted); their product, the recovered circulation $\Gamma_{\text{est}}/\Gamma$ (black), stays bounded in $[0.70, 1]$, within $5\%$ for $D < 0.45$ (shaded). The recovery test (Fig. 2D–F) includes only whiskers passing within $D \leq 1.5$ (marked); over that range the geometric core-radius over-read grows from $0$ to $\approx 40\%$, the same magnitude as the measured $r_0$-error there ($14$, $31$, $39\%$ at the 50th, 80th, 90th percentiles), which suggests that the off-center geometry alone accounts for most of the spread.

# 6. Whisker hydrodynamics and moment-to-velocity (m2v) map

The whisker’s lift and drag bending moments relate to the local velocity through its measured mean hydrodynamic (lift and drag) coefficients $C_L(\alpha)$, $C_D(\alpha)$, where $\alpha = \arctan(v/u)$ is the angle of attack of the local velocity ($\alpha = 0$ is the condition where the narrow side of the whisker faces the local flow). The coefficients were adopted from (*35*), where they showed insensitivity to Reynolds number and were therefore treated as Re-independent. They are defined in the whisker-local reference frame, for the operating condition of the narrow side facing forward, as observed for a seal (*39*). The tabulated values (Table S5, Fig. S5A) show two complementary behaviors. $C_L$ is odd in $\alpha$ and zero at $\alpha = 0$, rising steeply through the operating point to $C_L(90^\circ) \approx 3.26$; the steep slope makes the whisker a high-gain transducer of the transverse velocity. $C_D$ is even in $\alpha$ with $C_D(0) \approx 0.65$ (a shallow local minimum, about four-fifths of its peak $\approx 0.83$ near $30^\circ$), falling to $\approx 0$ at $90^\circ$. At the operating point the whisker therefore carries zero net lift but a steady drag, whose level sets the free-stream speed.

Table S5. Mean whisker hydrodynamic coefficients versus angle of attack $\alpha$ (whisker-local frame, narrow side forward; from (*35*)). $C_L$ is odd in $\alpha$, $C_D$ even.

| $\alpha$ (deg) | 0 | 15 | 30 | 45 | 60 | 75 | 90 |
| --- | --- | --- | --- | --- | --- | --- | --- |
| $C_D$ | 0.65 | 0.73 | 0.83 | 0.73 | 0.53 | 0.28 | 0.00 |
| $C_L$ | 0.00 | 0.80 | 1.63 | 2.23 | 2.77 | 3.10 | 3.26 |

The forward map $(u, v) \mapsto (M_D, M_L)$, with $M_{D,L} \propto V_{\text{mag}}^2 C_{D,L}(\alpha)$, is nonlinear but invertible; we precompute the inverse $(M_D, M_L) \mapsto (u, v)$ as a gridded interpolant (Fig. S5B, C). The same simulation-derived moment-to-velocity map was also used to convert experimental sensor bending moments to velocity.

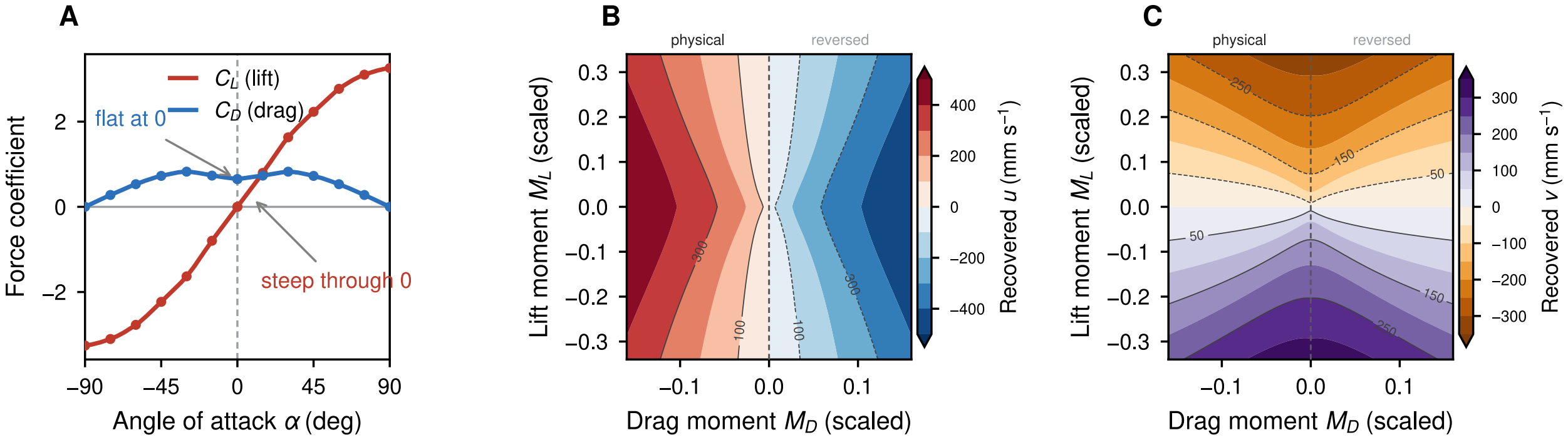

**Fig. S5. The moment-to-velocity (m2v) map. (A)** Mean whisker force coefficients versus angle of attack $\alpha$ (Table S5). $C_L$ (lift) is odd and steep through $\alpha = 0$, making the whisker a high-gain transducer of transverse velocity. **(B, C)** The precomputed inverse map $(M_D, M_L) \mapsto (u, v)$, shown as separate contour fields over a window spanning both signs of $M_D$. The moment axes are normalized by the load-model factor $\rho A L/4$, which is the mid-span moment arm $L/2$ times the dynamic-pressure area $\rho A/2$. They therefore read as the product $C V^2$. Given a measured $M_D$, $M_L$ pair, the corresponding velocity components can be interpolated from this map.

# 7. Encoding validation

The validation consisted of two parts. First qualitatively, we showed that the temporal signature of the bending signals due to individual vortex passage was robustly observed across simulation and physical sensor measurements (Fig. 2B and C). Second quantitatively, we showed that the vortex parameters obtained using the inversion algorithm agreed with the ground truth measured directly from the flow field (Fig. 2D–F). Here we describe the details about the methods and data of these two validations.

For qualitative validation, we created the waveform ensembles in Fig. 2B and C by selecting signal segments corresponding to vortex passages from every simulation case ($\mathbf{33}$) and every experimental case ($\mathbf{21}$). The overall selection procedure was as follows:

- Select array placements (uniform indexing).
- Select whiskers within array placements (amplitude threshold).
- Scan lift signals of selected whiskers for candidate segments (peak finding).
- Filter segments using individual metrics.
- (Simulation only) gate segments using flow-derived ground truth.
- Capping number of selected segments per case by score.

For placement selection, 40 out of 1961 placements in simulation cases were first picked using uniform linear indexing. Then only placements in the developed part of a wake were kept ($x \gtrsim 150$ mm, $\sim 7.5D$, past the near-wake formation region). In experiment cases, all placements were included. Within a placement, whiskers whose signal amplitude was below a set fraction of the placement maximum were dropped. For the selected whiskers, candidate segments were identified by scanning the lift-moment signal for adjacent opposite-sign peak pairs using `scipy.signal.find_peaks` under a minimum peak spacing ($\approx 60$ ms) and a prominence of $0.4$ times the channel’s standard deviation. These candidates were scored by

$$\text{score} = \text{P2P} \times \text{Sym} \times \min(\text{Iso},\, 2) \times C, \qquad (S13)$$

the product of the peak-to-peak amplitude ($\text{P2P} = |v(t_-)| + |v(t_+)|$ over the two lift peaks at $t_-, t_+$), the balance of the two peak heights ($\text{Sym} = \min / \max$), the isolation from neighboring segments ($\text{Iso} =$ nearest-neighbor gap over the peak span, capped at $2$), and a clean-flip factor ($C = 1$ for a single zero crossing between the peaks, else $0.25$) (Fig. S6 illustrates these metrics, and both segment windows, on a typical waveform). The candidates were filtered using $\text{Sym} \geq 0.85$ and $\text{Iso} \geq 1.5$. In simulation the candidates were additionally gated by the wake’s flow-field vortex tracking, anchoring the selection to identified vortex passages; this gating (a tracked vortex within $20$ mm of the whisker with matching rotation sense) retained $85\%$ of the top-scored candidates, which showed that the signal-based selection isolated predominantly real vortex passages and thus was valid for the physical sensor measurements. Finally, only the top few per case were kept (a cap of $8$ per simulation flow case and $12$ per experimental flow case) so that no prolific case dominated the selection. Each kept passage was normalized to unit peak-to-peak amplitude and to a peak-to-peak-normalized time $\tau$ centered on the core crossing, then resampled onto a common grid spanning $|\tau| \leq 1.7$ (Fig. S6); the panels plot the ensemble median and interquartile band. For the lift (Fig. 2B) the selection was split by rotation sense; each band pooled $\approx 250$ vortex passages ($252\text{–}254$ simulation, $252$ experimental). For the drag cue (Fig. 2C), the bending moments are converted to velocity first to better show the concavity. The segment window was the full passage extent, spanning the two outer zero-crossings that bracketed the peak pair (Fig. S6). The streamwise velocity of each segment was rotation-aligned and detrended and normalized by the peak-to-peak amplitude of co-located transverse velocity as $\tilde{u} = \text{sign}(\Gamma)\, \text{detrend}(u)/|v_{pp}|$. The segment selection was grouped based on the passing side of the vortex relative to the whisker; the groups held $231\text{–}258$ simulation and $252$ experimental vortex passages. In simulation the grouping used the true offset derived from the flow field, thus the panel showed that the passing side set the drag concavity. Since the experiment had no flow-field truth, the grouping used the concavity sign (based on the value of $\tilde{u}$ at segment center) of the selected segments. The experimental bands showed that real drag waveforms fell into the same two forms.

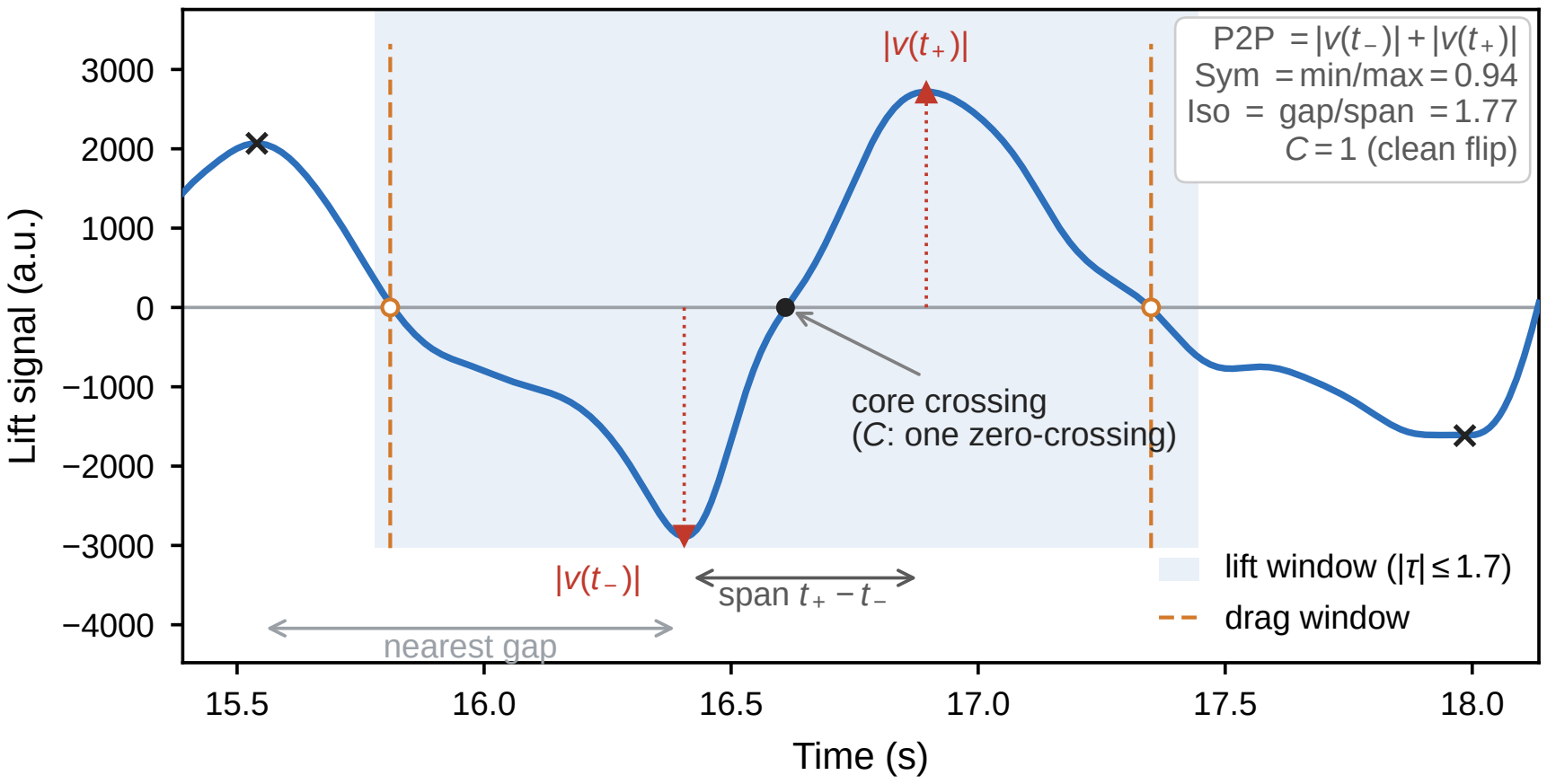

**Fig. S6. The signal segment metrics for the waveform ensemble.** A lift-moment trace from one whisker sensor in a water-tunnel record. A candidate segment is the adjacent pair of opposite-sign lift peaks at $t_-, t_+$ (red); their summed height is the peak-to-peak amplitude $\mathrm{P2P}$, their ratio is the balance $\mathrm{Sym}$, and the single zero crossing between them (black) is the clean core-crossing flip ($C = 1$). The isolation $\mathrm{Iso}$ is the nearest-neighbor gap (gray) divided by the peak span; black crosses mark the neighboring peaks. These four factors form the candidate score that ranks segments for the ensembles. The lift window (shaded) uses a fixed interval $|\tau| \leq 1.7$ about the core crossing while the drag window (orange dashed, open circles) runs out to the two outer zero-crossings bounding the passage.

For the quantitative validation, the recovery test (Fig. 2D–F) compared vortex parameters read from a closest-passing whisker against the vortex fitted to the CFD field. For each of the $33$ flows, array placements were chosen at random. In an interactive flow-and-signal viewer, an operator scrubbed the flow frames and marked rectangular regions around the center of well-defined vortices at the passage time and noted the whiskers enclosed in it (Fig. S7A). The ground-truth vortex in each region was obtained by a nonlinear least-squares fit of the vortex-plus model to the CFD velocity field. The vortex-plus model was a Lamb–Oseen vortex on a linear background flow written as

$$\mathbf{u}(x, y) = v_\theta(r)\,\hat{\boldsymbol{\theta}} + \left(a_0 + a_1 x' + a_2 y',\ b_0 + b_1 x' + b_2 y'\right), \qquad (S14)$$

where $v_\theta(r)$ (Eq. S2) is the vortex swirl velocity with $(x', y') = (x - x_c,\, y - y_c)$ measured from the vortex center, $r = \sqrt{x'^2 + y'^2}$, and $\hat{\boldsymbol{\theta}}$ the azimuthal unit vector. The fit returned the center $(x_c, y_c)$, core radius $r_0$, and circulation $\Gamma$ (and the unused six background coefficients); the signed passing distance $d$ follows from the whisker position relative to the center. The estimate used the single whisker signals alone, through the same Lamb–Oseen peak relations derived above (Eq. S5 and Eq. S6): $r_0$ from the lift peak-to-peak spacing, circulation from the peak transverse velocity together with $r_0$, and the passing side from the drag concavity times the rotation sense. Keeping one record per unique vortex gave $111$ passages across the $33$ flows. Panels D and E restricted to the $98$ passages that came within $1.5\,r_0$ of a vortex, where the encoding errors were smaller; panel F used all $111$ since the side encoding was less sensitive to the offset, pooling multiple whiskers per passage into $210$ side predictions.

In Fig. S7B, the cumulative distribution of the core-radius relative error $|r_0^{\text{est}}/r_0 - 1|$ (the quantity of Fig. 2D), is binned by vortex passing distance $d/r_0$ (dots mark each bin's median). The distribution shifts toward larger error as $d/r_0$ increases: median error **0.11**, **0.17**, **0.20** for the passing-distance bins $d/r_0 = $ **0–0.5**, **0.5–1.0**, **1.0–1.5**. Therefore, vortices passing closer to a whisker are inverted more accurately, agreeing with the analytical over-read that grows with passing distance (Fig. S4).

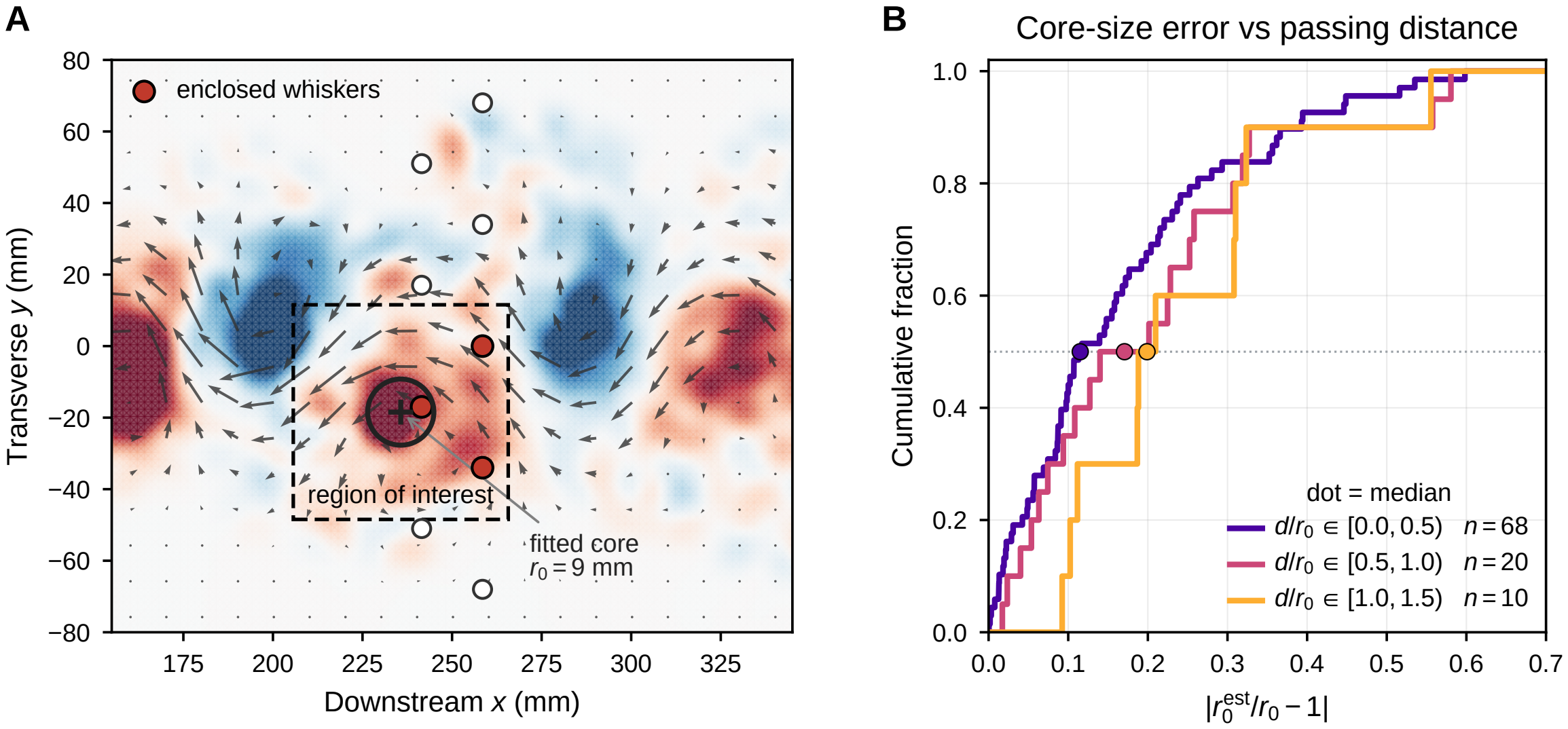

**Fig. S7. Recovery-test ground truth, and core-radius error versus passing distance. (A)** An example manual pick in the interactive flow-and-signal viewer: the spanwise $z$-vorticity of a single-cylinder wake frame with the velocity quiver (free-stream removed). The staggered nine-whisker array (circles) is overlaid at one placement; an operator marks a rectangular region of interest (dashed) around a passing vortex, and the vortex-plus model (a Lamb–Oseen core on a linear background) is least-squares fitted to the flow inside it. The fit gives the ground-truth center, core radius $r_0$ (fitted circle), and circulation. Whiskers enclosed by the region (filled) are read for estimates. **(B)** Cumulative distribution of the core-radius relative error $|r_0^{\text{est}}/r_0 - 1|$ binned by vortex passing distance.

# 8. Streaming vortex-event extractor

Based on the inversion described in SM5, we have developed a streaming vortex-event extractor that computes vortex parameters from incoming whisker signals and consolidates signal-whisker detections into array-level events. The extraction consists of several stages. First, for each sensor the two bending moments are mapped to the local inline and transverse velocities $(u, v)$ through the moment-to-velocity map (SM6). On physical sensors the bending moments are conditioned before this conversion (simulation signals are used as recorded). Each channel is first detrended by subtracting a **5** s trailing moving-average, which removes the slow sensor drift, and then low-pass filtered to suppress the vibration due to self-induced vortex shedding ($\sim$ **15–25** Hz) that the whisker simulation does not produce. The low-pass is a third-order Butterworth at a **4** Hz cutoff (`scipy.signal.butter`, realized as second-order sections) applied forward-only with `scipy.signal.sosfilt`; both the detrend and the filter use only past samples.

The extractor detects the alternating positive and negative extrema that potentially mark vortex passages using SciPy’s `find_peaks` on $v$ and $-v$. Height and spacing thresholds for the peak search are set from the signal received so far: the height threshold from a running RMS, and the minimum peak spacing from an estimate of the shedding half-period. That estimate is a $250$ ms prior until the dominant FFT period of the signal received so far has a spectral signal-to-noise above $5$, after which the FFT period is used for the whole record, where the SNR is the linear ratio of the dominant bin of the amplitude spectrum $|\mathrm{FFT}(v)|$ (DC removed) to the mean magnitude of the remaining bins, excluding a narrow band around the peak. A repair step then inserts any missing opposite extremum so that the peaks strictly alternate. Since a vortex’s core crossing is the steeper flank and the shallower one merely connects one vortex to the next, the extractor keeps the segments whose $|\Delta v/\Delta t|$ is a local maximum. Then the rotation sense is determined by the sign of the steeper segment’s leading peak. The time of the passage is the sub-sample zero-crossing time in that segment. Each vortex thus gives, per sensor, a swirl amplitude, a peak spacing, a rotation sign, and a side, the last being the sign of the co-located inline signal ($u$) concavity.

Detections of the same vortex across sensors are grouped into array-level events. A single-whisker detection joins a group when its arrival time, corrected for the streamwise sensor offset, and its rotation sign match those of the group. The event’s coupled lateral position and core radius are then found together. The vortex position $y_v$ is set by fitting the transverse-amplitude profile across the whiskers to a Lamb–Oseen swirl kernel $|v|(y) = A\,V_{y\,\mathrm{max}}(|y - y_v|/r_0)$ (Fig. S8); this one-dimensional least-squares search of $y_v$ depends on $r_0$, while accurate $r_0$ from the peak spacing needs the peak-spacing factor $\xi_p(D)$, which grows with the pass distance $D = |y - y_v|/r_0$. This is solved iteratively, starting from a head-on guess ($D = 0$) and iterating until $r_0$ converges (capped at four iterations) with the loop:

1. localize $y_v$ by the transverse-amplitude fit, using the current $r_0$;
2. compute the geometric pass distance $D = |y - y_v|/r_0$ at each sensor;
3. update $r_0$: since the two lift peaks lie at $\pm\xi_p(D)\,r_0$, each sensor’s estimate is half its peak-to-peak spacing divided by $\xi_p(D)$, and the event $r_0$ is their amplitude-weighted median.

The circulation then follows from the fitted swirl amplitude and $r_0$. It is worth noting that for the whisker array, the vortex location is mainly determined using the profile fit using the per-whisker passing side as bounds. In cases where the event is detected by only one whisker, $y_v$ is set half a whisker spacing to the side. In Fig. S8, the per-whisker passing side is plotted and shows good agreement with the fit.

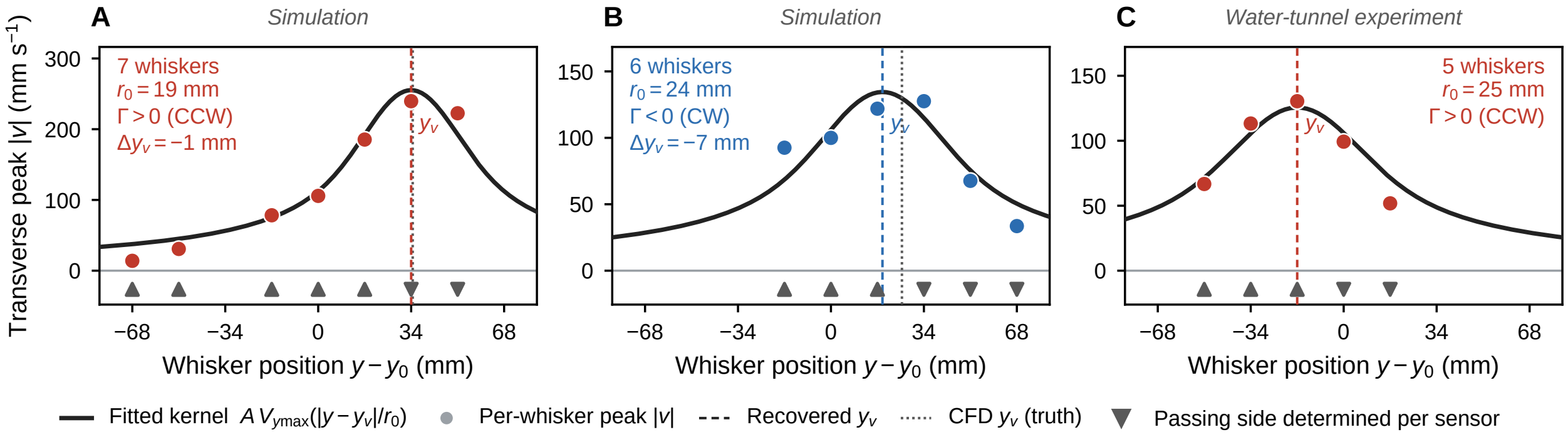

**Fig. S8. Cross-sensor consensus fit that merges per-sensor detections into single vortex events.** As a vortex passes, each whisker records a transverse-velocity peak $|v|$ (dots, colored by rotation sense); these amplitudes fall on the Lamb–Oseen swirl kernel $|v|(y) = A\,V_{y\,\mathrm{max}}(|y - y_v|/r_0)$ (black line). A one-dimensional least-squares fit locates the lateral vortex position $y_v$ (colored dashed line). Triangles along the bottom mark the passing side determined per sensor; the flip brackets $y_v$ between two whiskers. **(A, B)** Two simulation placements, where the CFD vortex track provides a ground-truth $y_v$ (gray dotted line); recovered and true positions agree to $\Delta y_v = -1$ and $-7$ mm. **(C)** A physical sensor measurement example; the same kernel fits the measured amplitudes (no ground truth). Recovered core radius and rotation sense ($\Gamma > 0$ counterclockwise, $\Gamma < 0$ clockwise) are annotated per panel.

The convection speed that scales these peak timings into spatial sizes is itself derived per event. The two staggered sensor columns ($\Delta x = 17$ mm) are cross-correlated at their strongest members for the time-of-flight $U_{\mathrm{conv}} = \Delta x/\Delta t$.

Finally, a suppression is applied in the extractor to clean the event stream. Redundant faint echoes are removed: when a far-edge sensor only catches the far field of a vortex that a stronger sensor already resolved, that weak duplicate is dropped if a stronger same-sign event coincides with it within $0.6$ of a shedding half-period.

The extractor is causal in the sense that its output at time $t$ depends only on the signal received up to $t$. It is worth noting that it is not incremental: at every perception update it is applied to the whole record received so far and returns the complete event list, so the events can be revised at later updates. One update on six seconds of signal, extraction plus the network pass, took a median of $89$ ms and a 95th percentile of $160$ ms on a single CPU core, against the $0.2$ s update interval. The cost grows with the length of the record because the whole record is re-processed. However, the length of the record can be limited, as with the six-second window used here, to keep the system real-time.

# 9. Dataset, model architecture, training, and metrics

We labeled each array placement in the wake with a two-slot ground truth, slot A for the upper object (larger $y$) and slot B for the lower. Each slot held a shape class $\{C, S, T, \varnothing\}$ and the object-center position relative to the array (in mm). The label followed from the known object geometry if the transverse flow velocity across the array at a placement was above a small threshold ( $\tau_v = 0.005$ in the simulation’s velocity units). Otherwise, both slots were labeled empty $\varnothing$ because the array was deemed to sit outside the wake and only sensed flow noise. At the widest spacing ($4.0\,D$), where the two wakes separate (Fig. S2), a per-object wake-touch test (the array within one half-width of an object’s wake plus a $17$ mm margin) set which objects a placement sensed. Therefore, placements in the $4.0\,D$ flow cases were possibly labeled with one object, both, or neither; at the closer spacings ($1.1$–$2.5\,D$) the wakes from the two objects were considered merged or strongly interacting, so above-threshold placements always carried both objects in their labels. Fig. S9 illustrates the labeling using two representative flow cases. Because the label depended only on array position within a known wake, the physical sensor recordings, for which the flow field was not measured, inherited the label of the co-located placements in the simulation.

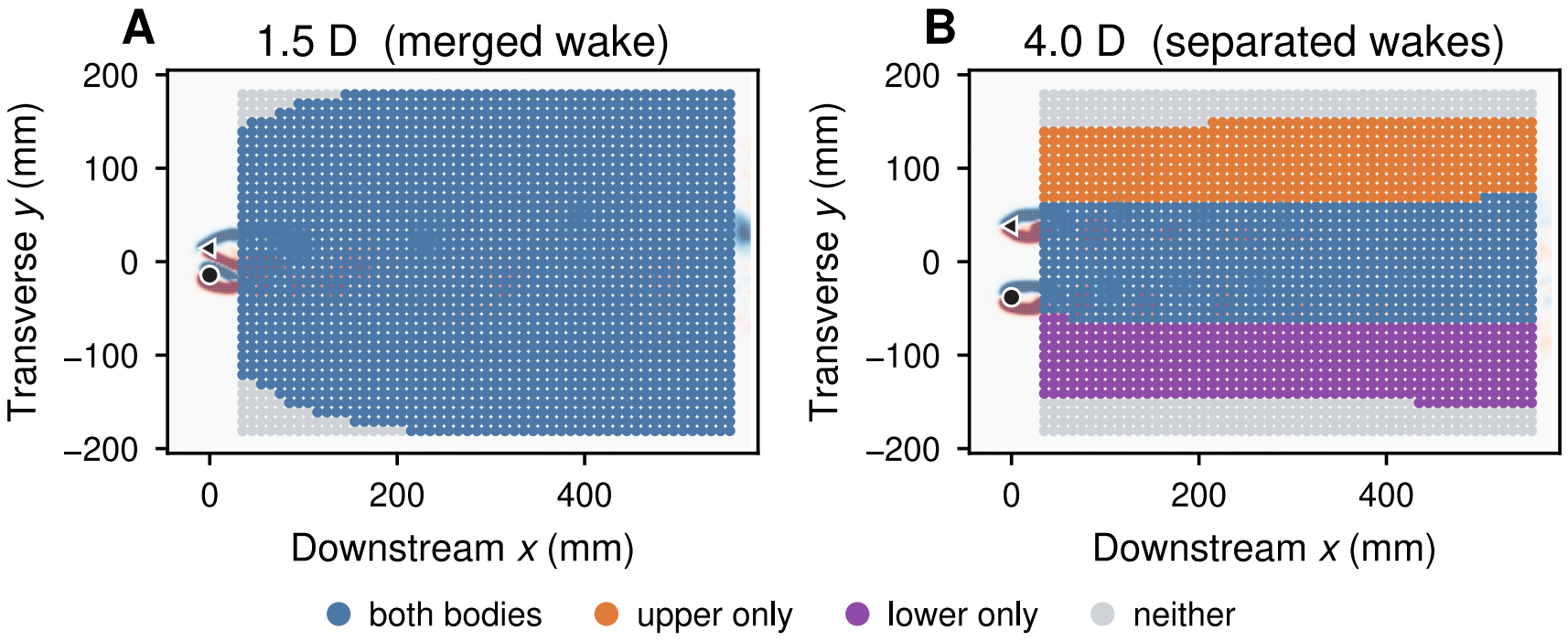

**Fig. S9. Placement labeling by which wakes the array touches.** The simulation placement grid for a circle–triangle pair (triangle upper, circle lower), each placement colored by its ground-truth label: both objects, the upper object only, the lower object only, or neither. **(A)** At $1.5\,D$ the two wakes have merged into one, thus any placement in the wake senses both objects and only ‘both’ and ‘neither’ occur. **(B)** At $4.0\,D$ the wakes have separated, so a placement off to one side sits in a single wake and senses one object, and all four categories appear. Objects are drawn to scale at the origin; the faint $z$-vorticity shows the wake at one instant.

We used a 6-second signal window as the data unit. Each window was reduced to events by one pass of the streaming vortex extractor over the full six seconds. For physical sensors, the 60-second recordings were broken into nine non-overlapping $6$-second windows. The resulting dataset held $64{,}712$ simulated windows (one per placement over the $33$ cases) and $6{,}121$ real windows (nine per placement over the $682$ experimental placements, fewer where a recording was short or noisy). Among two-body placements both objects were present at $84\%$ (simulation) / $88\%$ (experiment), a single object at $9$–$12\%$, and neither at the remainder (simulation only).

Results were reported first within the simulation domain and then across four simulation-to-real transfer regimes (Table S6). The simulation windows were split $90/10$ by window into $58{,}241$ training and $6{,}471$ held-out; the experimental windows were split by array placement (no position appears on both sides) into $3{,}979$ training and $2{,}142$ test ($443$ and $239$ placements). The four transfer regimes shared this single $2{,}142$-window real test set and differed only in training data: zero-shot deployed the simulation-trained model unchanged; scratch trained on the real training windows alone; warm-start initialized from the simulation model and fine-tuned on them; and **mixed** pooled the simulation and real training windows. Each of the three trained regimes reserved $\sim 10\%$ of its training windows for early stopping.

Table S6. Dataset splits and evaluation regimes. Simulation windows are split $90/10$ by window; real windows by array placement ($443$ train / $239$ test). The four transfer regimes are evaluated on one common real test set.

| Regime | Training windows | Test windows |
| --- | --- | --- |
| Sim | 58,241 simulation | 6,471 simulation |
| Zero-shot | 58,241 simulation (no real) | 2,142 real |
| Scratch | 3,979 real | 2,142 real |
| Warm-start | 58,241 simulation → 3,979 real | 2,142 real |
| Mixed | 64,712 simulation + 3,979 real | 2,142 real |

The structure of the neural network is plotted in Fig. S10. The perception model was a causal recurrent network over the time-ordered event stream (*43*), implemented in PyTorch with a single gated recurrent unit (GRU, `torch.nn.GRU`) core preceded by a linear–GELU–LayerNorm token embedding and followed by two-layer MLP heads. Each vortex event’s ten-dimensional feature vector held five raw quantities the extractor read off the signal (arrival time $t_0$, transverse offset $y$, core radius $r_c$, downstream convection speed $U$, and rotation sign $\operatorname{sgn}\Gamma$) and five derived features: the inter-arrival gap $\Delta t$ to the previous event, the log-circulation $\log(1 + |\Gamma|)$, the two components of a one-hot rotation encoding, and an induced-velocity interaction cue $\operatorname{sgn}\Gamma \cdot \log|\Gamma| \cdot y$ (continuous features were z-scored on the training split). This vector was embedded by a small token network (a linear map to width $64$, GELU, layer normalization, and dropout $0.2$), and the embedded events were consumed in arrival order by a single-layer GRU of hidden width $96$ that carried a running state. Because the event list can be revised between updates (SM8), the GRU read the current list from its start at every update instead of carrying its state from one update to the next. The state after the last consumed event feeds two per-object heads (slot A the upper object, slot B the lower), each a two-layer MLP that emitted a four-way shape logit over $\{C, S, T, \varnothing\}$ and a position: the mean $(x, y)$ together with a log-variance for a Gaussian position likelihood (*44*).

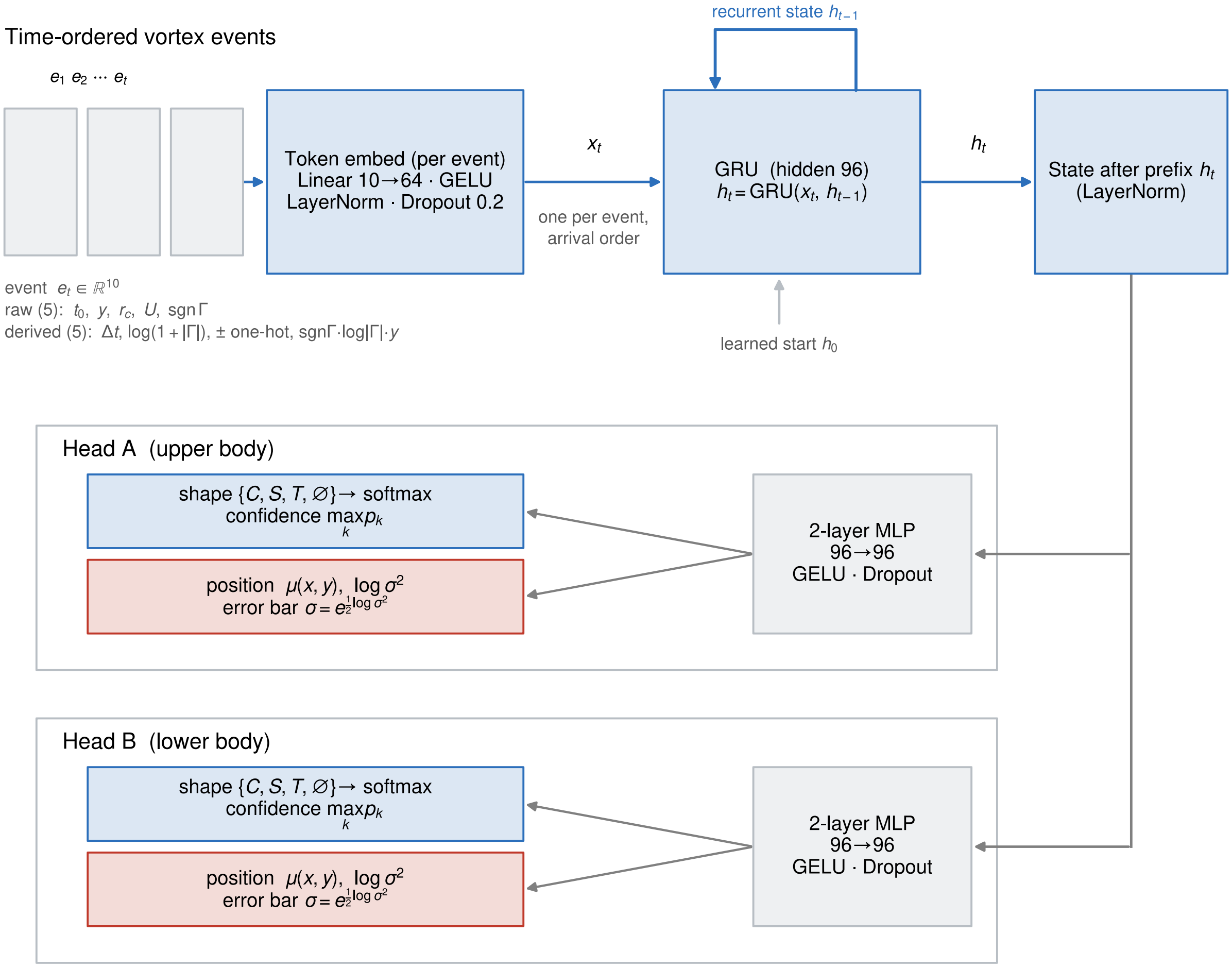

**Fig. S10. The streaming perception network.** Each vortex event is a ten-dimensional token: five raw quantities read off the signal by the extractor (arrival time $t_0$, transverse offset $y$, core radius $r_c$, downstream convection speed $U$, and rotation sign $\mathrm{sgn}\,\Gamma$) and five derived features (the inter-arrival gap $\Delta t$, the log-circulation $\log(1 + |\Gamma|)$, the two components of a one-hot rotation code, and the induced-velocity interaction cue $\mathrm{sgn}\,\Gamma \cdot \log|\Gamma| \cdot y$), with continuous features z-scored on the training split. A per-event token embedding (linear map to width $64$, GELU, layer normalization, dropout $0.2$) feeds a single-layer GRU of hidden width $96$ that consumes the events in arrival order from a learned start state and carries a running state. The layer-normalized state after any prefix of events feeds two per-object heads (A upper, B lower); each is a two-layer MLP that emits a four-way shape logit over $\{C, S, T, \varnothing\}$ (softmax gives the shape confidence) and a Gaussian position (the mean $(x, y)$ and a per-axis log-variance). Reading the state after any prefix enables the model to perceive at arbitrary event length.

We used cutoff augmentation for the training: every window was truncated to a uniformly random fraction of its events, resampled per example and per epoch. Therefore, the model was supervised at arbitrary event counts rather than only on the full window. The loss was class-weighted cross-entropy on the two shape heads plus a masked Gaussian negative-log-likelihood on the positions, where empty slots supervised only the shape (an absent object had no position). Training used AdamW (learning rate $3 \times 10^{-4}$, batch size $64$) for up to $80$ epochs with early stopping (patience $25$) on the mean validation accuracy across cutoff fractions, reserving a tenth of each training set for that validation.

We used a slot’s presence probability $1 - p(\varnothing)$ for presence confidence and the shape-conditional maximum $\max_{k \in \{C,S,T\}} p(k)/(1 - p(\varnothing))$ for shape confidence. Calibration of the shape decision was quantified by the expected calibration error (ECE) (*45*): present-slot predictions were sorted by the softmax probability of their most likely class into ten equal-width confidence bins $B_1, \ldots, B_{10}$, and the ECE averaged the gap between that confidence and the bin accuracy over the held-out test set,

$$\mathrm{ECE} = \sum_{m=1}^{10} \frac{|B_m|}{N} \left| \mathrm{acc}(B_m) - \mathrm{conf}(B_m) \right|. \qquad (S15)$$

The softmax confidences were already well-calibrated: $\mathrm{ECE} = 0.003$ on the held-out simulation set and $0.145$ on the real warm-start test set. For the position uncertainty, the per-axis log-variance head was trained directly by the masked Gaussian negative-log-likelihood above. Therefore, the reported error bar $\sigma = \exp(\frac{1}{2}\,\text{log-variance})$ is a learned aleatoric spread (*44*) that widens where the events are ambiguous and tightens as the events accumulate.

The following metrics were evaluated per object-slot:

- *Present-object shape accuracy*: the fraction of correct shape calls over the slots that truly hold an object, i.e., the four-way decision restricted to $\{C, S, T\}$-labeled slots.
- *Presence accuracy*: the fraction of all slots whose present-versus-empty call is correct, a slot being called present when its most likely class is not $\varnothing$.
- *Phantom rate*: the fraction of truly-empty slots the model wrongly fills with an object (a hallucinated presence).
- *Position error*: the mean absolute error of the recovered object-center over present slots, split into a transverse (cross-wake, $y$) and a downstream (streamwise, $x$) component in mm.
- *Risk–coverage*: the accuracy retained when only the most-confident fraction of predictions is kept, from $100\%$ down to $10\%$ coverage.

For the curves of performance against observation time (Fig. 4A–D), the events at each observation time $t$ were extracted from the first $t$ seconds of signal alone, and a record with no event yet ($15\%$ of simulation and $4\%$ of real windows at $0.5$ s) was scored from the network’s start state. The model, trained on truncations of the full-window event lists, was not retrained for this protocol.

Table S7 reports the final causal streaming model on the held-out sets. In the simulation domain the model read shape at $0.83$ accuracy and presence at $0.94$, localizing the object to $7.6$ mm across the wake and $43$ mm along the stream. On the real-sensor test set the four transfer regimes ranked as expected. Zero-shot deployment of the simulation model transferred presence ($0.89$) but hallucinated objects (phantom rate $0.84$) and mislocated them ($89$ mm streamwise), because the recovered event scale on real sensors differed from simulation; any exposure to real data removed the phantoms (scratch, warm, and mixed fall to $0.13$–$0.24$), and warm-starting from the simulation model was best overall ($0.61$ present-object shape, $0.91$ presence, $10$ mm transverse).

Table S7. Final causal streaming model performance, per regime, on the held-out sets. Position errors are mean absolute, in mm.

| Regime | Present-object shape | Presence | Phantom | $y$ err | $x$ err |
| --- | --- | --- | --- | --- | --- |
| Simulation | 0.834 | 0.942 | 0.106 | 7.6 | 42.6 |
| Zero-shot | 0.450 | 0.889 | 0.842 | 20.3 | 88.6 |
| Scratch | 0.557 | 0.891 | 0.131 | 11.5 | 54.1 |
| Warm-start | 0.611 | 0.909 | 0.151 | 10.1 | 48.5 |
| Mixed | 0.535 | 0.880 | 0.242 | 12.9 | 60.6 |

# 10. Use of AI-assisted tools

Claude Code (Anthropic), running the Claude Opus 4.8, Opus 5, Sonnet 4.6, and Fable 5 models, was used as an interactive coding assistant during this study. Its use in code that affects the results reported here was confined to the scripts that compute the encoding-validation statistics (SM7), the streaming vortex-event extractor (SM8), the dataset assembly and the training and evaluation pipeline for the perception model (SM9), and the scripts that render the figures from the computed results. In each case the authors specified the algorithm, reviewed the implementation, and verified its output. The authors take responsibility for the correctness of the analysis and of all reported results.